\documentclass[final,3p,times]{elsarticle}
\usepackage{amssymb}
\usepackage{amsmath}
\usepackage{multirow} 
\usepackage{url}
\usepackage{xcolor}

\newcommand{\commented}[1]{}
\graphicspath{{figures/}}

\journal{Nuclear Instruments and Methods A}

\begin{document}

\begin{frontmatter}



\title{A New System for Measurement of Absolute Photon Flux at the High Intensity $\gamma$-Ray Source}


\author[Duke,TUNL]{F.Q.L. Friesen}
\author[Duke,TUNL]{S.W. Finch}
\author[NCCU,TUNL]{M.W. Ahmed}
\author[JMU]{A. Banu}
\author[JMU]{L. Cressman}
\author[JMU]{A. Ebner}
\author[GW,TUNL]{D. Godagama}
\author[Duke,TUNL]{C.R. Howell}
\author[Duke]{S. Jia}
\author[Montclair]{S. Estupinan Jimenez}
\author[UNC,TUNL]{H.J. Karwowski}
\author[USNA]{R.C. Malone}
\author[Duke,TUNL]{E. Mancil}
\author[Duke,TUNL]{R. Mendez}
\author[Duke,TUNL]{S. Mikhailov}
\author[Saskatchewan]{R.E. Pywell}
\author[LLNL]{A.P.D. Ramirez}
\author[LLNL]{J.A. Silano}
\author[Duke,TUNL]{W. Tornow}
\author[LLNL,Duke]{A.P. Tonchev}
\author[Duke,TUNL]{N. Walton}
\author[Duke,TUNL]{Y.K. Wu}
\author[Duke,TUNL]{J. Zhou}

% Re-formatted affiliation for nice commas - RCM
% Also re-ordered to match author list order
% Did not include "addressline" field (for street address)
\affiliation[Duke]{organization={Department of Physics, Duke University},city={Durham},state={NC},postcode={27708},country={USA}}
\affiliation[TUNL]{organization={Triangle Universities Nuclear Laboratory},city={Durham},state={NC},postcode={27708},country={USA}}
\affiliation[NCCU]{organization={Department of Mathematics and Physics, North Carolina Central University},city={Durham},state={NC},postcode={27707},country={USA}}
\affiliation[GW]{organization={Department of Physics, The George Washington University},city={Washington},state={DC},postcode={20052},country={USA}}
%\affiliation[SBC]{organization={Department of Engineering, Sweet Briar College},city={Sweet Briar},state={VA},postcode={24595},country={USA}}
\affiliation[JMU]{organization={Department of Physics and Astronomy, James Madison University},city={Harrisonburg},state={VA},postcode={22807},country={USA}}
\affiliation[Montclair]{organization={Department of Physics, Montclair State University},city={Montclair},state={NJ},postcode={07043},country={USA}}
\affiliation[UNC]{organization={Department of Physics, University of North Carolina},city={Chapel Hill},state={NC},postcode={27599},country={USA}}
\affiliation[USNA]{organization={Volgenau Department of Physics, United States Naval Academy},city={Annapolis},state={MD},postcode={21402},country={USA}}
\affiliation[Saskatchewan]{organization={Physics and Engineering Physics, University of Saskatchewan},city={Saskatoon},state={SK},postcode={S7N 5E2},country={Canada}}
\affiliation[LLNL]{organization={Nuclear and Chemical Sciences Division, Lawrence Livermore National Laboratory},city={Livermore},state={CA},postcode={94550},country={USA}}

%\affiliation{organization={},%Department and Organization
%           city={},
%          postcode={}, 
%         state={},
%        country={}}

%% Abstract
\begin{abstract}
A new system has been developed for measuring the absolute $\gamma$-ray flux at the High Intensity Gamma-ray Source facility with an uncertainty of $\le3\%$ for photons in the energy range 4-100 MeV. The general method involves using remotely variable high-precision copper attenuators placed both upstream and downstream of a transmissive scintillating paddle detector, combined with a nearly $100\%$ efficient NaI detector located at the end of the beam line. Several new components were commissioned: detectors which measure photon scattering from the cavity mirrors, the downstream copper attenuator set, a rebuilt 4-paddle coincidence-based measurement system, and a dedicated data acquisition system. An important new capability is absolute calibration of flux measurement devices over their full dynamic ranges, allowing count rate linearity to be characterized up to the maximum flux the accelerator can produce. We also report $^{nat}$Cu$(\gamma,tot)$ cross-sections, including atomic and nuclear components, which may be useful for constraining photon attenuation calculations. The commissioning process included measurements of the $^{197}$Au($\gamma,n)^{196}$Au cross section by photon activation technique. The measured cross sections are in excellent agreement with the literature values. 
\end{abstract}



%% Keywords

\end{frontmatter}



\section{Introduction}
\label{sec:intro}

The High Intensity $\gamma$-ray Source (HI$\gamma$S) facility at the Triangle Universities Nuclear Laboratory (TUNL) delivers one of the most intense, nearly monochromatic, and fully polarized photon beams in the world, presently tunable from 1 to 100~MeV \cite{higs_weller_ahmed, Weller2009}. Many past and planned experiments at HI$\gamma$S require knowledge of the absolute photon flux with a high degree of accuracy. However, the unique characteristics of the HI$\gamma$S beam make this a nontrivial requirement to achieve. Beam intensities reaching up to $10^{9}$~$\gamma$/s on target are ideal for studying rare and exotic nuclear processes, and are now achievable at some energies, but have historically proven challenging to measure directly. Many HI$\gamma$S experiments aim to benchmark nuclear data and distinguish between competing theoretical models at the few-percent level, therefore precise knowledge of the absolute flux is crucial, and often one of the dominant contributions to the overall experimental uncertainty.

The HI$\gamma$S facility supports a broad scientific program spanning a wide range of photon beam energies and detector configurations, making a single ``one-size-fits-all'' flux measuring solution difficult. Many published analyses have avoided relying on the absolute $\gamma$-ray flux. This has been done, for example, by publishing asymmetry ratios that exploit the beam polarization~\cite{Mueller2014} or normalizing to results from Bremsstrahlung facilities~\cite{Johnson2023}. The system described here was designed with the intent of shifting flux determination from an experiment-specific process to a more standardized capability of the facility.

We describe a new system to calibrate the absolute photon flux measured in transmissive scintillator paddle monitors by attenuating the primary beam with high-precision copper attenuators, placed both upstream and downstream of the main flux paddle system. The highly efficient ``Molly" NaI detector is used as the absolute reference. The new system enables absolute calibration of the flux measurement devices over their full dynamic ranges, up to the maximum flux produced by the accelerator. This technique incorporates several new components: cavity mirror scattering detectors (MPAD and MPAD2), a downstream copper attenuator set, a rebuilt 4-paddle coincidence-based transmissive system (4PAD), and a dedicated digitizer-based data acquisition system. 

\begin{figure*}[]
    \centering
    \includegraphics[width=1.0\linewidth]{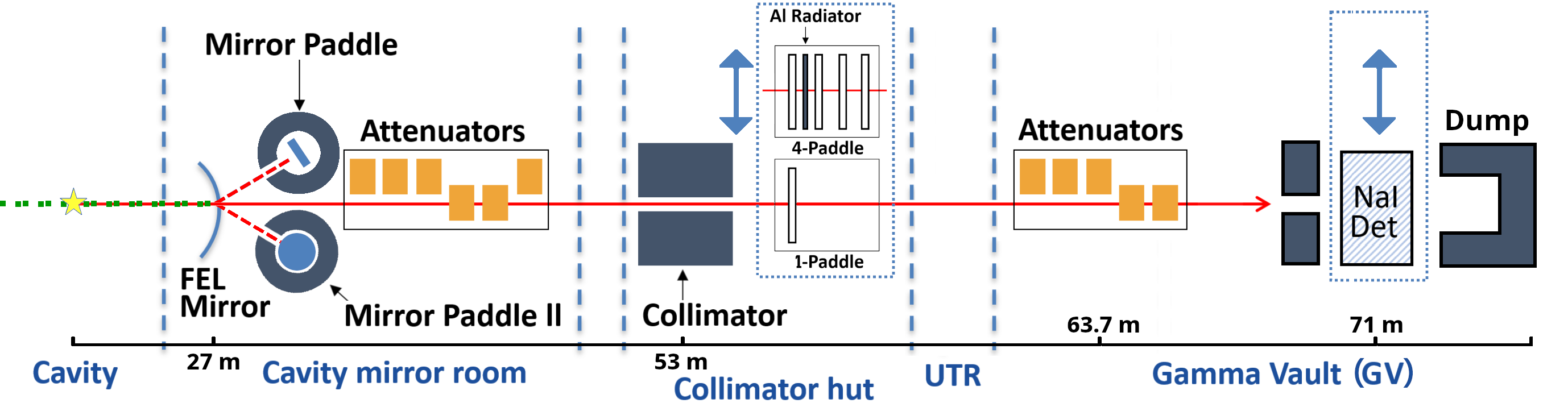}
    \caption{Simplified representation of the new flux measurement setup at HI$\gamma$S. The $\gamma$-ray production point at the center of the mirror cavity is depicted as a star at the far left side of the figure. The beam passes through the downstream mirror, with a fraction scattered into the mirror paddle detectors. The upstream set of variable copper attenuators is located against the downstream wall of the mirror room and several meters from the mirror. The collimator hut contains the main collimators for the $\gamma$-ray beam, followed by a movable carriage containing the 1PAD and 4PAD systems. The downstream attenuators are usually located against the upstream wall in the GV target area. A remotely movable table just upstream of the beam dump allows for the Molly NaI detector to be inserted into the beam path behind a 5 cm diameter lead collimator. Vertical blue dashed lines represent shielding walls between areas. Distances from the collision point to relevant devices are also denoted.}
    \label{fig:schematic}
\end{figure*}

The central idea of the calibration system is to expose in-beam monitor detectors to known photon fluxes up to the full accelerator output. This is accomplished with two sets of measurements, where copper attenuators upstream of the detector being calibrated are varied with and without the presence of a thick attenuator downstream of the detector as shown in Fig.\ref{fig:schematic}. The effect of the thick downstream attenuator is measured in-situ. This downstream attenuation and some small corrections related to the absolute NaI detector efficiency are used to form a conversion factor between yields measured in NaI and incident photons on the detector being calibrated.

The key capability enabled by the work described in this manuscript is the absolute calibration of any flux measurement device without model dependence. The original setup was forced to limit the incident rate on upstream detectors during flux calibrations to as much as 4 orders of magnitude below their expected operating rates, but this restriction was removed by the addition of downstream attenuators. The quality and repeatability of flux calibrations were also improved by the addition of mirror paddle detectors for cancellation of fluctuations in accelerator output. An improved 4PAD transmissive detector system was constructed based on the operating principle of the previous 5-paddle system. Finally, a dedicated data acquisition (DAQ) system was implemented to run the flux calibrations and provide a detailed accounting of relevant pileup and dead-time effects. The digitizer-based architecture allowed the Molly detector to tolerate higher rates while maintaining accuracy, which increased the number of data points taken per calibration.

A general introduction to photoabsorption is given in Sec.~\ref{sec:Photoabsorption}, the physical apparatuses are detailed in Sec.~\ref{sec:setup}, possible accelerator related complications are discussed in Sec.~\ref{sec:fluctuations}, the flux measurement technique is shown in Sec.~\ref{sec:procedure}, relevant uncertainties are discussed in Sec. \ref{sec:unc}, and the system results are compared with $^{197}$Au activation cross section in Sec.~\ref{sec:activation}. Finally, conclusions are presented in Sec.~\ref{sec:conclusions}.

\section{Photoabsorption Method}
\label{sec:Photoabsorption}
Our calibrations make use of the photon attenuation technique ~\cite{Absorption, hubbell1982, ahrens1985}.  In this method, the total absorption cross section $\sigma(E_\gamma)$ of photons at energy $E_{\gamma}$ is determined by measuring the attenuation of photons passing through an absorber. This strategy has been employed in past experiments to measure $\sigma(E_\gamma)$ \cite{gurevich1980, lepretre1981, ahrens1975, gurevich1976, moss2003}. 

If $N_0(E_{\gamma})$ and $N(E_{\gamma})$ are the number of photons with energy 
$E_{\gamma}$ entering and transmitted through the absorber, respectively, then the attenuation is described by:
\begin{equation}
    \frac{N(E_{\gamma})}{N_0(E_{\gamma})} 
    = \exp\!\left[-\frac{L\,\rho\, x}{A}\,\sigma_\gamma(E_{\gamma})\right] 
    = \exp\left[-n\,\sigma_\gamma(E_{\gamma})\right] ,
    \label{eq:attenuation}
\end{equation}
where $L$ is Avogadro's number, $\rho$ and $x$ are the density and thickness of the absorber, respectively, $A$ is the atomic mass of the absorber material, $\sigma(E_\gamma)$ is the total photoabsorption cross section, and 
$n = L\rho x/A$ is the areal density of absorber nuclei (nuclei per cm$^{2}$).

\begin{figure}[ht]
    \centering
    \includegraphics[width=1\linewidth]{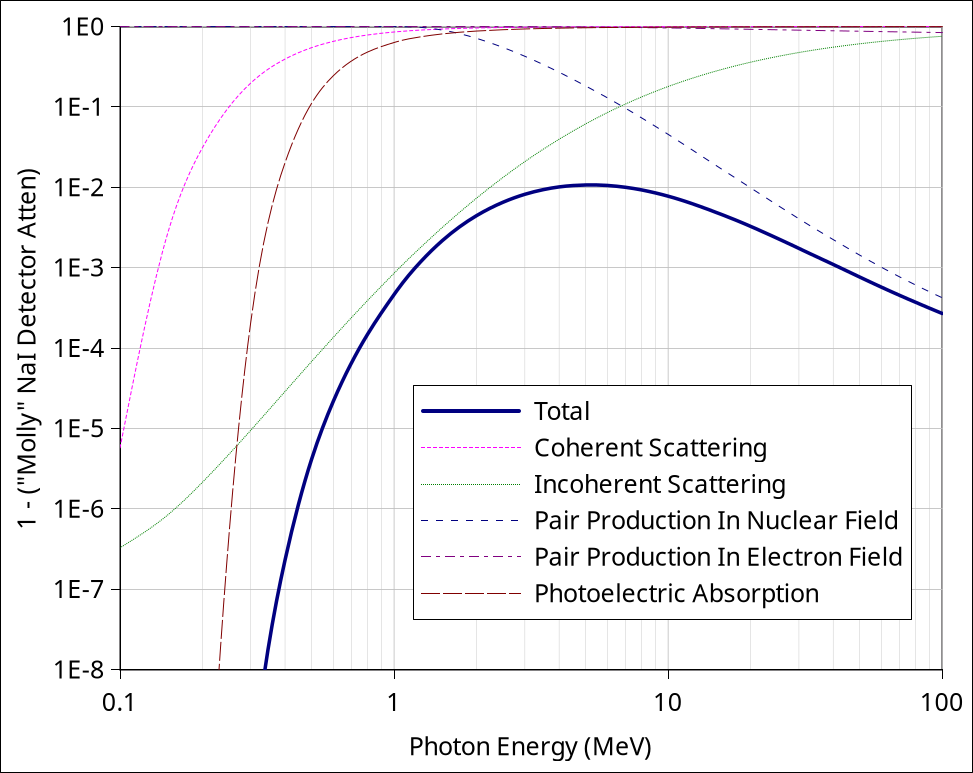}
    \caption{Energy dependence of the transmission of the NaI detector crystal used in this work as a function of incident energy, broken down by relative contribution from different processes. These are predictions from XCOM \cite{XCOM} and assume a crystal density of 3.67 g/cm$^3$ and depth of 35.56 cm. The upper limit of the y-axis represents complete transmission.}
    \label{fig:molly_atten}
\end{figure}

%For photons with energies exceeding the neutron or charged-particle separation energies, 
The total photoabsorption cross section can be written as
\begin{equation}
    \sigma_{\gamma}(E_{\gamma}) 
    = \sigma_{\mathrm{non\text{-}nucl}}(E_{\gamma}) 
    + \sigma_{\mathrm{nucl}}(E_{\gamma}) \,,
    \label{eq:total_cs}
\end{equation}
where $\sigma_{\mathrm{nucl}}(E_{\gamma})$ is the nuclear absorption cross section, and $\sigma_{\mathrm{non\text{-}nucl}}(E_{\gamma})$ is the sum of the non-nuclear interaction processes, namely Compton scattering, the photoelectric effect, and pair production
\begin{equation}
    \sigma_{\mathrm{non\text{-}nucl}}(E_{\gamma}) 
    = \sigma_{C} + \sigma_{\mathrm{ph}} + \sigma_{p} \,.
    \label{eq:non_nucl}
\end{equation}
Figure \ref{fig:molly_atten} illustrates the energy dependence of the non-nuclear processes for the NaI detector used in the present work. The photoelectric effect is the dominant process at sub-MeV energies. In the few MeV range, Compton scattering (coherent and incoherent) becomes the primary contribution. Pair production takes over as the dominant process at higher energies.

These atomic cross sections are usually calculated theoretically and tabulated in EPICS2023~\cite{EPICS}, which is included in ENDF/B-VIII.1 \cite{ENDF}, and NIST's XCOM~\cite{XCOM} databases for elements, compounds, and mixtures over a broad range of photon energies. Once the non-nuclear contribution is known, the nuclear absorption cross section is extracted:
\begin{equation}
    \sigma_{\mathrm{nucl}}(E_{\gamma}) 
    = \frac{1}{n}\ln\!\left[\frac{N_0(E_{\gamma})}{N(E_{\gamma})}\right] 
    - \left(\sigma_{c} + \sigma_{\mathrm{ph}} + \sigma_{p}\right)
    \label{eq:nucl_cs}
\end{equation}
This quantity is incidentally accessible via the flux monitor calibration technique, though the requirements of flux calibrations are less demanding than those for an experiment explicitly designed to minimize absolute uncertainty on the measured nuclear cross section. The flux calibration depends on self consistency in attenuation behavior for a given accelerator configuration, rather than on knowledge of the absolute cross section, as discussed in Sec.~\ref{sec:procedure}.

\section{Overview of Experimental Setup}
\label{sec:setup}

At HI$\gamma$S, $\gamma$-rays are produced via Compton scattering of free-electron laser (FEL) light, confined to the optical cavity section of the storage ring, by electrons in the ring. The resulting high-energy photons then pass through the downstream cavity mirror and travel 53 m to the location of the user-selected collimator, which defines the energy resolution, physical size, and flux of the resulting photon beam. The upstream target room (UTR) is the first room which may contain an experimental setup, and is $\sim9$ m long. Experiments demanding more space are housed in the gamma-ray vault (GV) target area, the second target room in the path of the photon beam. 

The general approach documented here was developed to address shortcomings of the existing system through addition of the mirror paddle detectors (MPAD and MPAD2) to cancel out fluctuations in the electron beam current and optical cavity. A schematic of the new HI$\gamma$S flux measurement system is shown in Fig.~\ref{fig:schematic}. This configuration uses five remotely movable attenuator elements in the downstream assembly. The addition of the remotely controllable downstream attenuator set enables exposure of transmissive paddle devices to unattenuated beam during calibration. Much of the benefit of the method can be realized with a single well-chosen remotely movable attenuator downstream of the transmissive detector (typically the single paddle or 4PAD systems), and some of the data presented in this work were collected in this manner during development of the full system. The highly efficient Molly NaI detector, located just before the beam dump, is inserted into the attenuated beam during calibrations and provides the absolute flux reference for the system due to its blend of timing and energy resolution. The system as described here was first used in Ref.~\cite{Song2024}.

A data analysis program performs integration, pileup, and dead time estimates of the Molly NaI signal in real time, as well as similar appropriate corrections for other inputs. Simple background subtraction of an overnight run, taken with beam off, removes time and beam independent backgrounds, such as cosmic rays, which are typically a small contribution (unless the beam energy overlaps significantly with room background lines below 3 MeV). 

The details of the various components of this system, in addition to the DAQ system, are documented in Secs.~\ref{sec:mpad}-\ref{sec:daq}. Table \ref{tab:campaigns} details the beamline devices used during each campaign, and which figures the resulting data were used to produce.

\subsection{NaI Detector} %%%%%%%%%%%%%%%%%%
\label{sec:nai}

The Molly detector contains a 23.83 cm diameter, 35.56 cm deep, cylindrical NaI crystal coupled to six photomultiplier tubes (PMTs). It is the source of absolute flux calibration information and can be remotely moved into the beam (see Fig.~\ref{fig:schematic}). The PMTs are gain matched via the high-voltage supply and connected together near the bases into a single signal, which is sent to the counting room via low loss cable. The detector has a policy-imposed trigger rate limit of 25 kHz during calibrations, as anything above this rate will not be reliably correctable at the level of accuracy needed for such calibrations. This limit also protects the detector from damage. 

\begin{figure*}[h]
    \centering
    \includegraphics[width=0.8\linewidth]{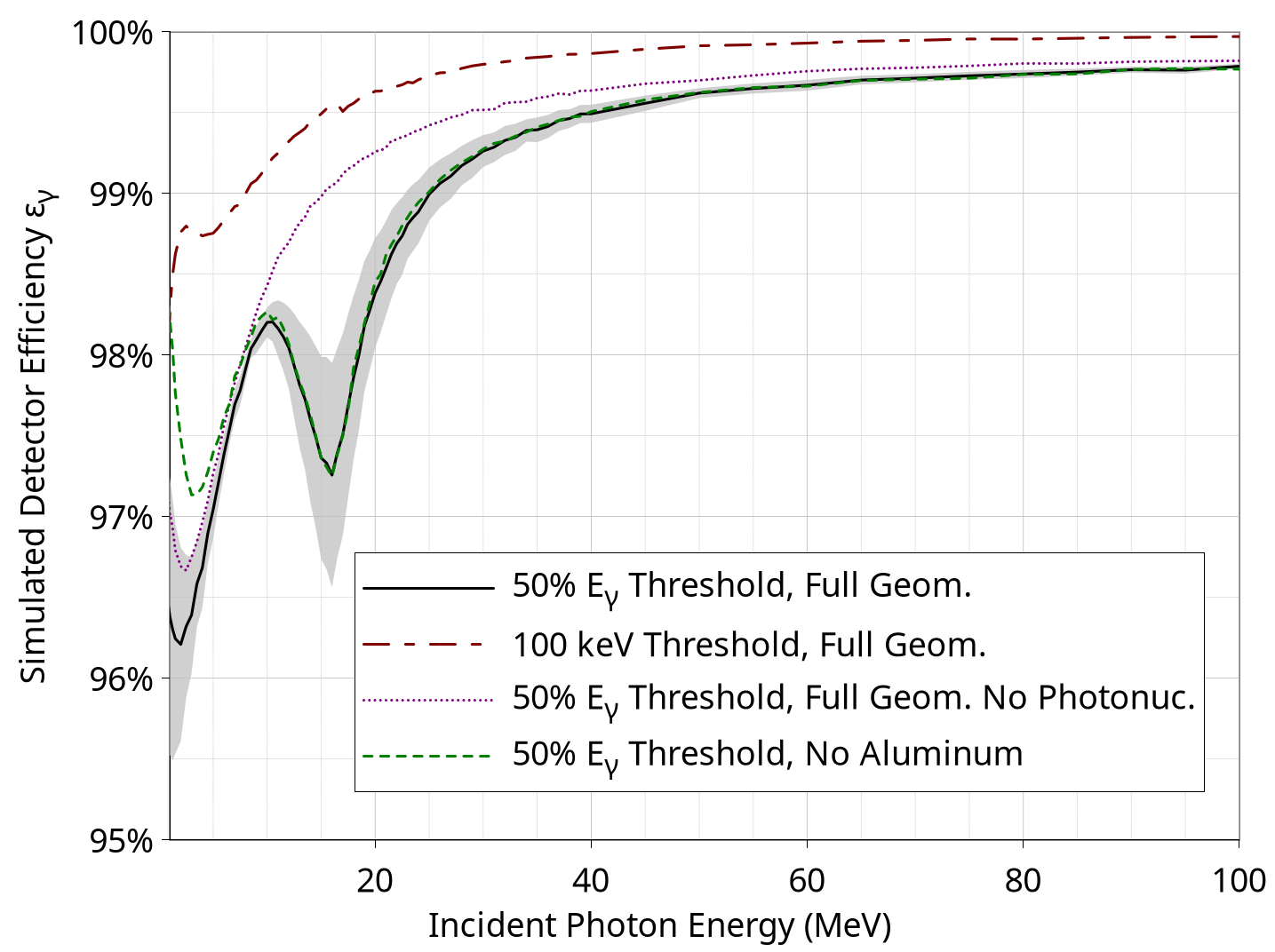} %molly_efficiency_geant4_pywell_NOAIR__LEthreshold0p5x_2p5mmalumfront_fullgeomNOPHOTNUC.png
    \caption{The efficiency of the ``Molly" NaI detector as a function of incident photon energy from a GEANT4 simulation. The black solid curve represents setting the lower NaI integration bound to 50\% of the beam energy per the general recommendations in this paper. The 100 keV threshold curve corresponds to using an unrealistically low integration bound as a reference point. The purple dotted curve corresponds to disabling all photonuclear reactions in the simulation. The green dashed curve shows the effect of removing the 2.5 mm thick aluminum front face of the detector. Air in the beam path was not included to isolate effects originating in the detector. The shaded band shows the recommended uncertainty.}
    \label{fig:molly_eff}
\end{figure*}

The estimated attenuation of photons by the NaI detector are show in Figure \ref{fig:molly_atten}. While the attenuation is near 99$\%$ at its lowest, it is important to note that a photon must deposit enough energy to reach threshold via its secondary electron(s) to be counted. In practice, the efficiency of the NaI detector is computed from a GEANT4 \cite{geant4} simulation shown in Fig. \ref{fig:molly_eff} (numerical values are provided for reference in \ref{sec:appn_molly}). Beam-detector interactions, propagation of particles through the crystal, and statistical effects from light collection and electrical noise are modeled. Each energy was simulated with $10^6$ incident photons. The simulated photons had negligible energy spread, but the beam diameter was realistic (corresponding to a 19.05 mm collimator). Pileup effects and backgrounds were not modeled in the simulation. The simulated energy spectra were integrated from a pulse height equal to one half of the incident photon energy, consistent with the data analysis recommendations.

Photonuclear reactions inside the crystal with products below the lower energy threshold are most significant between 10 and 35 MeV (see Fig. \ref{fig:molly_eff}). The dip in NaI efficiency near 16 MeV results from the $^{127}I(\gamma,n)$ reaction with a 9.1 MeV Q value. The cross section also peaks near this energy. The available experimental cross-section data vary from 0.22 to 0.3 b at the peak \cite{Bramblett1966BR31, Bergere1969BE32, Berman1987BE37, Berman1986BEZW}. An incident 15 MeV photon initiating this reaction will create products with a total energy of 5.9 MeV, which will be below the lower integration bound of 7.5 MeV, even in the event of full absorption. As the incident photon energy increases further, the $(\gamma,n)$ neutrons carry enough energy to potentially be counted, but with this higher energy also comes an increased probability of escaping the crystal. 

For beam energies above the 16.3 MeV Q value for $(\gamma,2n)$, a similar process repeats for the three-body reaction. This reaction has a cross section peak of 70 mb near 19 MeV, and a high energy tail extending to 30 MeV. However, the 3-body kinematics impose looser restrictions on the overall energy distribution of outgoing neutrons.

The magnitude of the efficiency correction is $<4\%$, so the uncertainty on the final calibration due to the efficiency itself is relatively small. Photonuclear effects are assumed to carry a $\pm15\%$ uncertainty to match the spread in the $(\gamma,n)$ data over the giant dipole resonance (GDR). To include uncertainty in materials and construction of the front face of the detector, the equivalent of a $\pm0.5$ mm uncertainty in the aluminum front cover is assumed. The combination of these effects is represented as a gray band in Fig. \ref{fig:molly_eff} and listed in Table \ref{tab:molly_eff}.

\begin{figure*}
    \centering
    \includegraphics[width=0.9\linewidth]{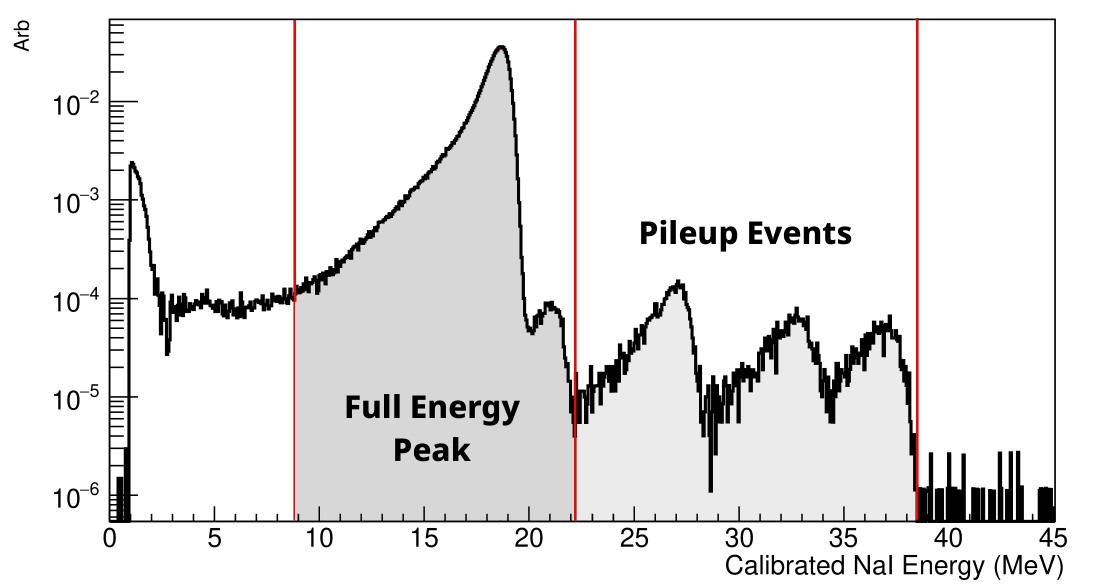}
    \caption{Example energy spectrum from the backing Molly NaI detector after subtraction of room background, taken with 18.5 MeV photons at 15 kHz to show pileup features. The x-axis shows the output of the energy trapezoidal filter. The events with energies between the lower integration bound and pileup threshold are counted once. In this example, the pileup window represents 2\% of the total incident photons in this example.}
    \label{fig:mollyE}
\end{figure*}

\begin{figure*}
    \centering
    \includegraphics[width=0.9\linewidth]{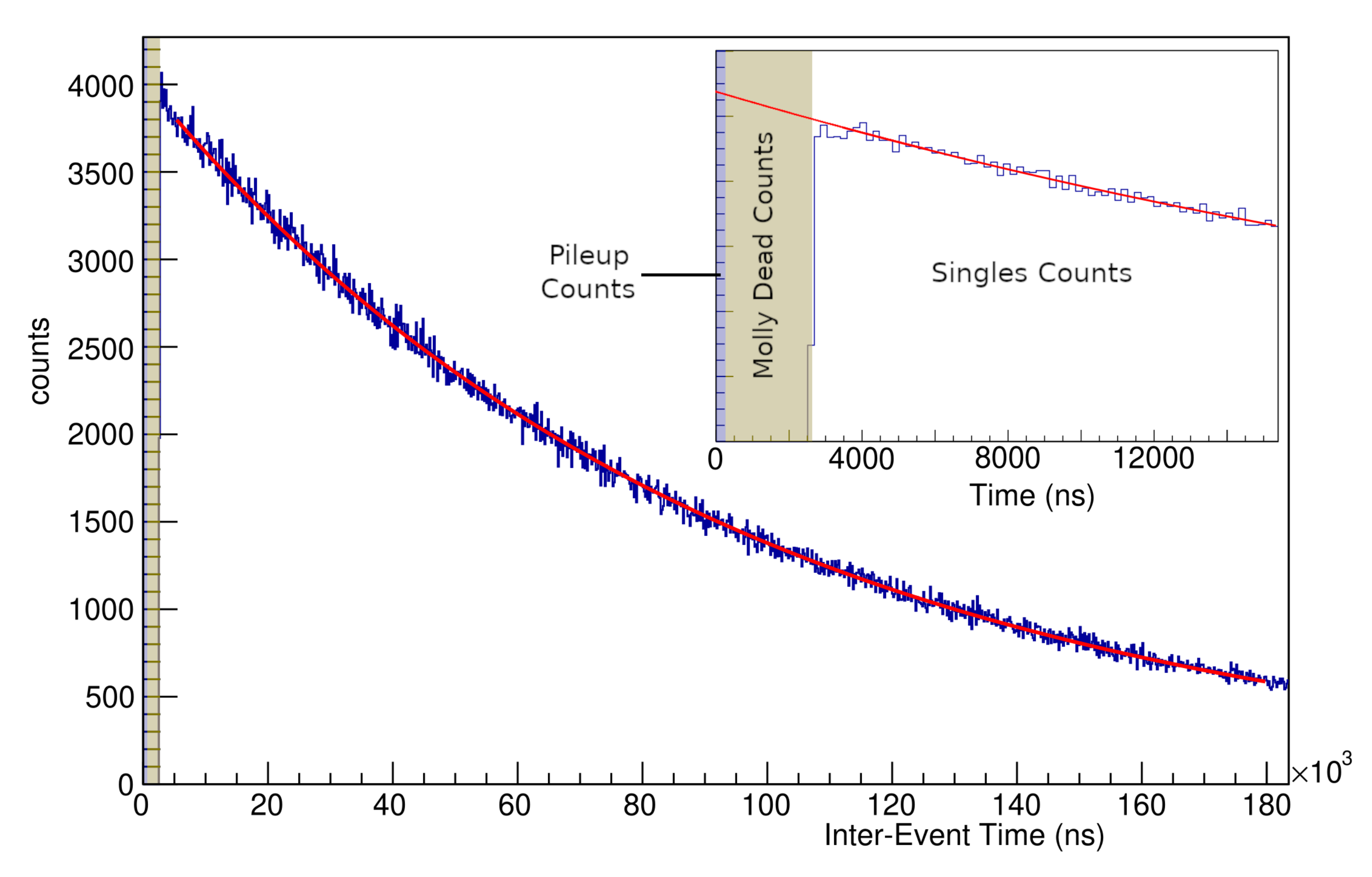}
    \caption{Example inter-event timing histogram from the backing Molly detector taken at high rate to show pileup features corresponding to those in Fig. \ref{fig:mollyE}. The x-axis shows the time between subsequent events such that software threshold requirements are met. }
    \label{fig:mollyT}
\end{figure*}

The detector is used to collect both time and energy information. The energy spectrum is interpreted as shown in Fig.~\ref{fig:mollyE} to collect pileup and timing information. The small peak just above the beam energy represents pileup of low-energy background photons with beam photons. Events with energy between the pileup threshold and upper integration bound are counted twice. The highest energy peak appears at twice the beam energy, and represents the pileup of two beam energy photons in the same beam burst. The peak with the next lowest energy is dominated by two beam energy photons arriving one beam cycle (179 ns) apart, which results in a lower amplitude after passing through the trapezoidal filter. The next peak is from photons differing by two beam cycles. Ultimately, it is unimportant which timing relationship a given pileup event had for the purposes of photon counting (though that information is available). Efforts were made to avoid overlapping the lower integration bound with background lines to ensure good background subtraction at lower beam energies.

Every event in the detector receives a timestamp, and those events within the relevant pulse height region for the beam energy are used to create the histogram shown in Fig.~\ref{fig:mollyT}, which is then used to interpolate the dead-time effect. The distribution is well-described with Poisson statistics and an exponential is fit to characterize the shape. The cutoff in the distribution near 2.5 $\mu$s is caused by dead-time associated with the digitizer acquisition settings. The fit function is used to extrapolate real events that arrive during the dead time window. Events arriving within the pileup timing window are the same pileup photons shown in Fig. \ref{fig:mollyE}, and are not included in the extrapolation, as they are properly counted as two photons in the analysis of the energy spectrum.

\begin{figure}
    \centering
    \includegraphics[width=1\linewidth]{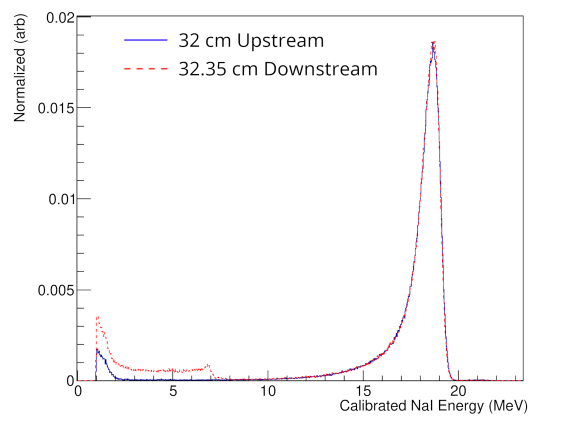}
    \caption{Molly detector spectrum shape comparison between 32 cm upstream attenuation (solid blue) and 32.35 cm downstream attenuation in the GV (dashed red). The spectra are normalized by the detector rate as integrated from $0.5\times E_\gamma$ (9.5 MeV) per the standard procedure. Room background has been subtracted. These data were collected near the peak of the GDR for natural copper without shielding the detector to show the largest effect. See text for additional details.}
    %this was run 5618 vs 5615 after BGsub
    \label{fig:ncapture}
\end{figure}

When the downstream copper attenuators were located in the gamma vault area with the NaI detector as shown in Fig. \ref{fig:schematic}, thermal neutron capture contributed to the energy spectrum below 7.5 MeV for $E_\gamma>12$ MeV (this effect is not observed when the downstream attenuators are located in the UTR). Fig. \ref{fig:ncapture} shows a comparison between 32 cm upstream and 32.35 cm downstream at $E_\gamma=19$ MeV. The difference in shape is caused by neutrons produced in the downstream copper thermalizing in the GV and eventually reaching the NaI detector, where they capture near the surface of the crystal. The subsequent de-excitation often involves two strong $\gamma$-ray lines near 7 MeV, which then produce a Compton tail, with possible contributions from lower energy de-excitation photons. The neutron capture portion of the spectrum is not time-correlated with the beam arrival. Therefore, a timing cut can be used to reduce these counts by about 75\%, as well as room backgrounds. 

The neutron capture spectrum does not shift with beam energy, so it does not impact the calibration for $E_\gamma > 16$ MeV where it is not integrated, nor does it matter for $E_\gamma < 9.9$ MeV where these reactions are below threshold. For experiments in this 6 MeV window, the simplest solution is to locate the downstream attenuators in the UTR. If that is not possible, the neutron capture contribution can be removed by using the shape of the spectrum shown in Fig. \ref{fig:ncapture} measured with the same amount of upstream attenuation as a reference. 

\subsection{Mirror Paddle and Mirror Paddle 2} %%%%%%%%%%%%%%%%%%
\label{sec:mpad}
The first Mirror Paddle (MPAD) detector was introduced by C.R.~Howell in 2020 and provides an independent source of photon flux normalization information from the downstream FEL mirror, far upstream of the beam collimator. The thin scintillating plastic paddle is mounted outside the beam path within a lead collimating enclosure, viewing the downstream FEL mirror with a polar angle of approximately 45$^\circ$. The MPAD efficiency varies significantly with energy such that count rates are typically from 40-8000 Hz at full flux, independent of collimator size. The rate is low enough that the detector retains its count rate linearity. During flux calibrations, the rate of $\gamma$-rays scattered from the mirror is used to divide out fluctuations in the accelerator output, which significantly improves the quality and reliability of the results.

%mpad2 PMT biased to +1400 V
The Mirror Paddle 2 (MPAD2) system was commissioned in June of 2025. It serves the same purpose as the original MPAD detector, but was designed to provide higher count rates (1-3 kHz) at the highest beam energies ($\ge60$ MeV) to enable faster flux calibrations. The original MPAD counted $\le$100 Hz at these energies. Though it is called MPAD2 after its function, physically it is a 2.54 cm diameter by 2.54 cm long CsF crystal instrumented with a 2.54 cm PMT. The detector is encased in a 2.54 cm thick lead annulus, with a 1 cm diameter hole serving as a collimator pointing toward the center of the mirror. The end of the lead enclosure opposite the PMT is covered with a 2.54 cm thick lead cap. The assembly is mounted just downstream of a 2.54 cm thick solid aluminum support beam. The stainless steel flanges of the mirror chamber also interrupt line of sight to the mirror. The polar angle relative to the mirror is $15^\circ$. The MPAD2 is roughly 50x more efficient than the MPAD at 100 MeV beam energy. 

Either mirror paddle can also be used to estimate flux independently, and the information needed to calibrate them is collected incidentally during the calibration of the main downstream paddle system in use. However, given their location much further upstream than the main beam collimator, there is sensitivity to changes in the beam alignment. For example, a change to the optical axis of the laser within the FEL cavity, or a change of beam emittance, can alter the MPAD sensitivity differently from devices further downstream. Mirror changes should also be expected to alter the calibration of MPAD and MPAD2. Lastly, the efficiency of both mirror detectors ($\gamma$-rays on NaI/MPAD triggers) depends strongly on the beam collimator size.

%\clearpage
\subsection{Single Paddle}
\begin{figure}
    \centering
    \includegraphics[width=1\linewidth]{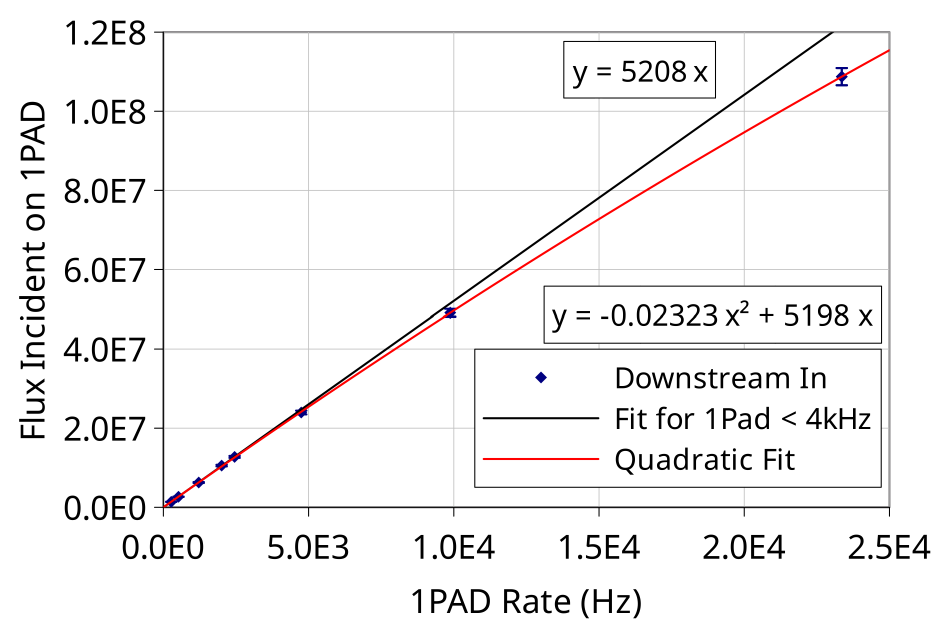}
    \caption{Measured single paddle rate as a function of incident flux as calculated from the Molly detector rate with downstream attenuation in place. The influence of pileup effects can clearly be seen through the negative concavity of the red quadratic fit curve. The linear fit includes only 1PAD rates below 4 kHz. These data were collected with 7.2 MeV photons.}
    \label{fig:1pad-nonlinearity}
\end{figure}

The ``single paddle'' (1PAD) detector is a $\approx1$ mm thick plastic scintillator coupled to a 5.08 cm diameter PMT. It can be remotely inserted into the unattenuated beam by the movable carriage for continuous absolute flux measurement once calibrated in-situ (see Fig. \ref{fig:schematic}). Its efficiency varies with energy, and typically becomes measurably nonlinear above roughly $10^7$ $\gamma/s$. The 1PAD has a single detector element and a single leading-edge discriminator threshold, so pileup mechanisms are a significant contributor to the nonlinearity. The 1PAD efficiency increases with rate, because individual sub-threshold events are able to exceed threshold when they co-occur at the same time (see Fig.~\ref{fig:1pad-nonlinearity}).

The 1PAD is also sensitive to its exact placement in beam, as the thin scintillator is connected to the PMT only from one side, introducing a left-right position dependence in the sensitivity. Therefore, it must be recalibrated if moved by any means other than the paddle elevator.  Changes in collimator size, and therefore beam diameter, also require recalibration. It is usable over the full energy range of the accelerator.

%In the past, the 1PAD was used primarily as a relative monitor because of the difficulty of obtaining an absolute calibration, as the 1PAD rate had be be brought just above background to avoid damaging the NaI detector prior to the existence of the downstream attenuators. A workaround was cross-calibration with other flux measurement systems such as photofission monitors and activation measurements. However, those methods are not applicable at all energies. 

%\clearpage
\subsection{4 Paddle System}
\label{sec:4pad}
The 4PAD system resides on the same carriage as the 1PAD, so the two cannot be used concurrently (though the first paddle in the 4PAD could be treated like the 1PAD). The system is composed of 2 mm thick EJ-212 plastic scintillator paddles and a thin aluminum radiator plate as shown in Fig.~\ref{fig:schematic}. The scintillators are coupled via lucite light guides to R1924A PMTs with gain of up to $2\times10^6$ coupled via lucite light guides. The system has an efficiency near 1.5-2\% assuming the beam energy is high enough to scatter or pair produce electrons capable of penetrating the last 3 paddles.  This corresponds to energies near or above the GDR, i.e. $E_\gamma\gtrsim 13$ MeV.  

The system is based on the same operating principle as the ``5 paddle'' system previously installed at HI$\gamma$S \cite{Pywell2009}. The first paddle is used as a veto to reject charged particles not produced in the radiator, and the three paddles after the radiator are placed in coincidence. An additional paddle was removed from upstream of the assembly, originally used as an active radiator during gain calibration of the following four paddles in beam. Gain matching of all paddles in the 4PAD system is now accomplished using cosmic rays. The new system is mounted in a way that permits the entire device to be rotated $90^\circ$ into a vertically-facing position to maximize the cosmic ray flux for gain measurements with minimally ionizing particles in the absence of beam.

To check gains, the paddles are temporarily connected to a Phillips 755 coincidence module, set to level 4, so that the DAQ will only trigger if a cosmic ray passes through all paddles at once. Roughly one day is sufficient to match the gains of the paddles to each other via PMT bias adjustment, followed by threshold adjustments as outlined in Ref.~\cite{Pywell2009}. This procedure is intended to catch unexpected equipment failures. The 4PAD efficiency is not sensitive to small changes in individual paddle discriminator thresholds. The spectra measured with beam and a three-fold coincidence between the last three paddles may be used to verify the thresholds. Spectra using the total 4PAD signal (three-fold coincidence plus veto) may then be used to verify the veto paddle threshold. Like the 1PAD, light collection in the 4PAD is sensitive to beam position, requiring recalibration if moved by any means other than the motorized elevator system.

%\clearpage

%\clearpage
\subsection{Attenuators}
\begin{figure}
    \centering
    \includegraphics[width=0.75\linewidth]{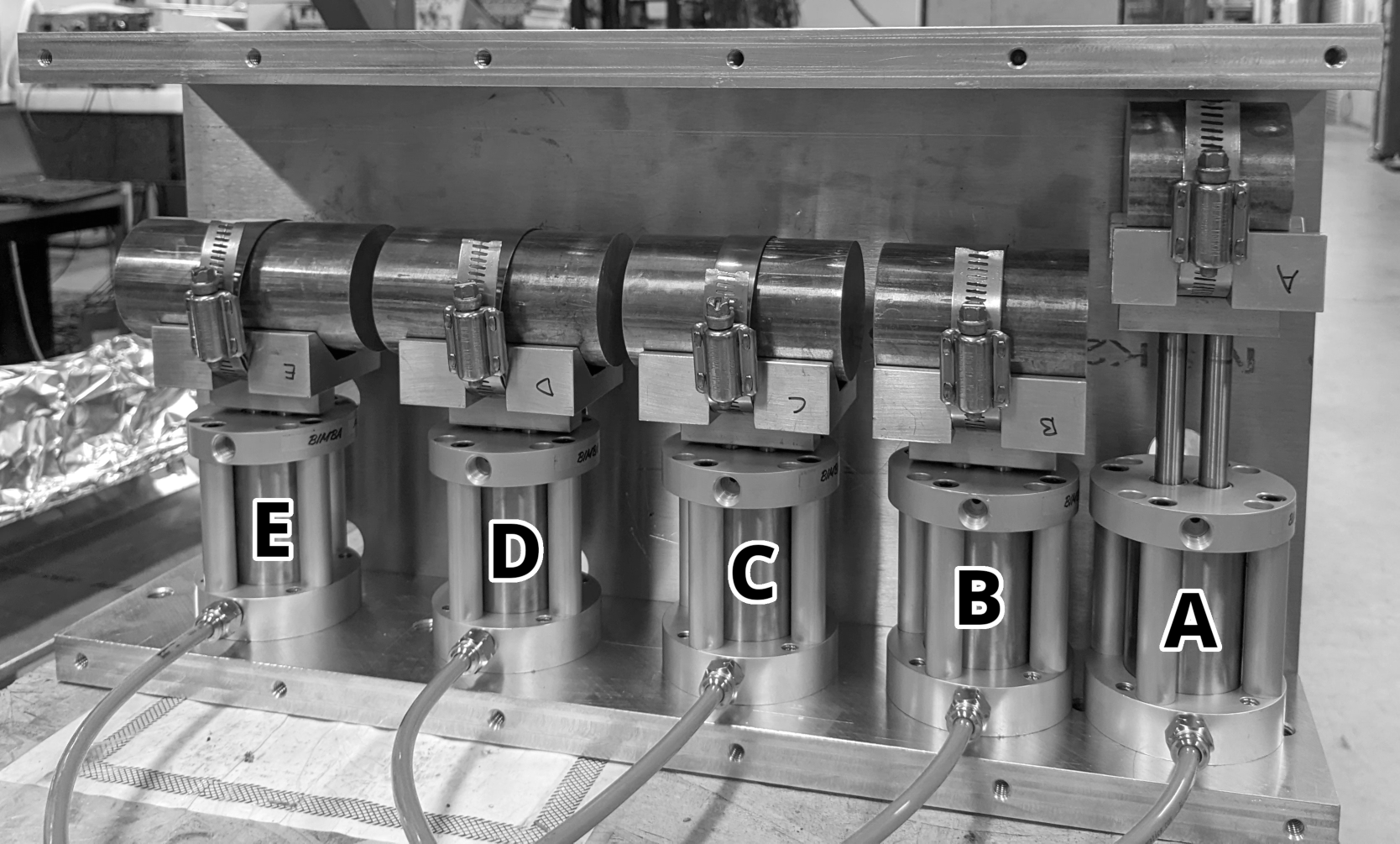}
    \caption{Photo of the partially disassembled downstream attenuator set showing attenuator blocks and their connections to the pneumatic cylinders. The 4.9 cm long (``A'') attenuator is shown inserted into the beam path.}
    \label{fig:ds_attens}
\end{figure}

There are two sets of remotely controllable copper attenuators used to calibrate the absolute efficiency of various in-beam devices using the Molly detector as a reference (see Fig.~\ref{fig:schematic}). The upstream set contains six independently controllable attenuators: four 8 cm thick, one 4.9 cm, and one 2.45 cm. The assembly is under vacuum in the mirror cavity room several meters downstream of the mirror. The downstream attenuator set, shown in Fig.~\ref{fig:ds_attens}, was designed to have the same total thickness as the existing upstream set, while maximizing the number of length combinations shared with the upstream set, and then maximizing the total number of unique length combinations and their evenness of spacing. See \ref{sec:appn_attn} for additional details. The purpose of the new downstream attenuator system is to vary the flux incident on all beam measurement devices over their full dynamic ranges. 

In concept, the upstream attenuators alone also allow for the 1PAD or 4PAD to be calibrated directly against the Molly detector by reducing the flux incident on both detectors to $\leq25$ kHz. However, the 4PAD is typically less efficient than 1/50 counts/$\gamma$, and the 1PAD efficiency is roughly 1/5000 counts/$\gamma$, depending on energy. This means that the maximum count rate in the 4PAD while calibrating using only the upstream attenuator and the NaI detector is approximately $\leq600$ Hz, which leaves several orders of magnitude of extrapolation to reach full beam flux. This was the standard method used by experiments prior to the existence of the downstream attenuator setup. In practice, the 1PAD absolute efficiency is too low to use this method, so cross-calibration with more sensitive devices was required.

%\clearpage
\subsection{Data Acquisition System}
\label{sec:daq}

The purpose of the flux DAQ system is to efficiently record data needed for $\gamma$-ray flux calibrations with minimal overhead. Data are analyzed in real time to provide quick feedback. Emphasis is placed on accurate accounting of pileup and dead time effects in the Molly detector.

A single Struck sis3316 125 MHz digitizer and a computer located in the HI$\gamma$S counting room serve as the data acquisition system for flux calibrations. All logic signals for detectors are fanned out in a nearby NIM crate for use by experimenters. Designating the logic and linear fans in the counting room as the central take-off point helps ensure that experiments receive the same signals as the flux DAQ. The Molly detector analog signal is digitized directly. The paddle devices, such as the 1PAD, 4PAD, MPAD, and MPAD2, all use hardware discriminators and ultimately supply a NIM logic signal to the digitizer. 

The DAQ also accumulates diagnostic pulse height spectra from each of the 4PAD elements given an external trigger. This is used to verify stability of the hardware thresholds. These spectra are histogrammed within the digitizer itself to cope with the multi-MHz individual trigger rates. Most channels are set up in this way, with the exception of those requiring timing information from individual events such as the NaI detector. 

The digitizer is controlled using the struck network UDP libraries, using a dedicated network card in the DAQ computer. A new instance of the live data analysis program is normally started automatically with each new run, which performs all calculations and corrections needed to produce yields for each run, and then presents the results to be copied into the clipboard and pasted into a spreadsheet or plain text file for background subtraction and fitting.

\subsection{Fast Beam Fluctuations}
\label{sec:fluctuations}
\begin{figure}
    \centering
    \includegraphics[width=1\linewidth]{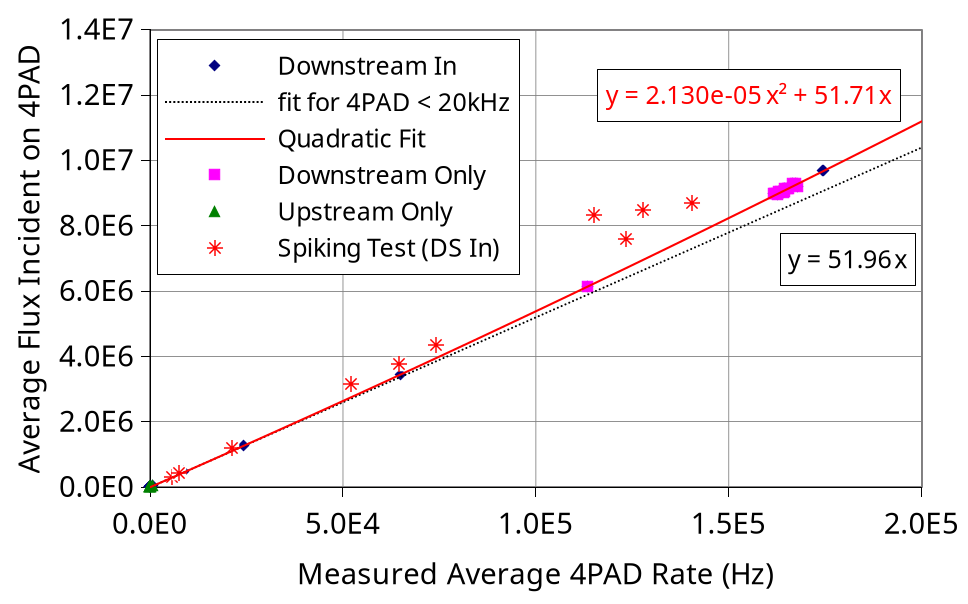}
    \caption{Nonlinearity of the 4PAD system measured at 100 MeV with (star points) and without (all other points) intentional beam spiking. The spiking also increases the 4PAD logic signal dead time reported by the digitizer from 10\% to 20\% at full flux, though that is already accounted for in this plot. The remaining inconsistencies are due to large fluctuations in flux on a sub-second timescale.}
    \label{fig:4pad_spiking}
\end{figure}

Complications from high rate can be easily corrected for if the average flux is close to the instantaneous flux. In practice, the accelerator output can fluctuate significantly on a timescale shorter than 1 s due to changes in the optical power in the cavity. These fluctuations (referred to as ``beam spiking'') are caused by a mixture of factors, and have the potential to complicate knowledge of the transmissive detector behavior at the highest fluxes presently achievable. The accelerator group has improved control over and monitoring of these oscillations. However, the relatively high efficiency of the 4PAD in particular motivates the need to characterize its nonlinearity using real beam, and to record an estimate of how much the instantaneous $\gamma$-ray rate differs from the average rate. An example of this effect is shown in Fig.~\ref{fig:4pad_spiking}.

Beam fluctuations are caused by three main mechanisms:
\begin{enumerate}
    \item The wiggler electromagnets are powered from a rectifier system using 6-phase AC power and capacitive filtering.  Small transients at various harmonics of the 60 Hz utility frequency (i.e. 60, 120, 180, ... Hz) can be present in the FEL beam.
    \item When operating in the VUV regime (typically near 190 nm), the FEL optical axis inside the mirror cavity can spontaneously develop oscillation due to periodic thermal expansion and contraction of the mirrors ($\lesssim100$ Hz). Accelerator operators monitor for and attempt to minimize this behavior.
    \item Fluctuations in optical power also occur at a rate determined by the geometric average of the FEL gain time ($\sim100$ $\mu$s for 190 nm FEL) associated with the gain, and the synchrotron damping time ( order-of-magnitude $\sim$6 ms, but depends strongly on beam energy). This is typically a few hundred Hz depending on configuration. This mechanism is used by operators to intentionally increase the beam spiking level for tests.
\end{enumerate}

To record a quantitative measure of the magnitude of these fluctuations at a given instant, an active rectifier was constructed (see Fig. \ref{fig:rectifier}) to extract the AC components of the optical beam in the laser cavity as measured by an ET-2020 pin photodiode. The output of the circuit was inverted with an Ortec 443A to match the dynamic range of other signals sent to the digitizer. The DC level was sampled at 10 Hz with timestamps recorded. 

The most conservative approach is for experiments to passively record the spiking signal in their main DAQ, and then throw out data associated with the level exceeding a pre-set limit during subsequent analysis. This limit can be estimated by running a partial flux calibration of the detector in question while the operators intentionally spike the beam at different levels (see Fig.~\ref{fig:4pad_spiking}). The required uncertainty of the experiment then limits the acceptable spiking level. In most circumstances the spiking does not reach problematic levels during beam delivery, but recording the level makes later corrections possible, should they be necessary.

\section{Calibration Procedure} %%%%%%%%%%%%%%%%%%%%%%%
\label{sec:procedure}

\begin{figure}
    \centering
    \includegraphics[width=1\linewidth]{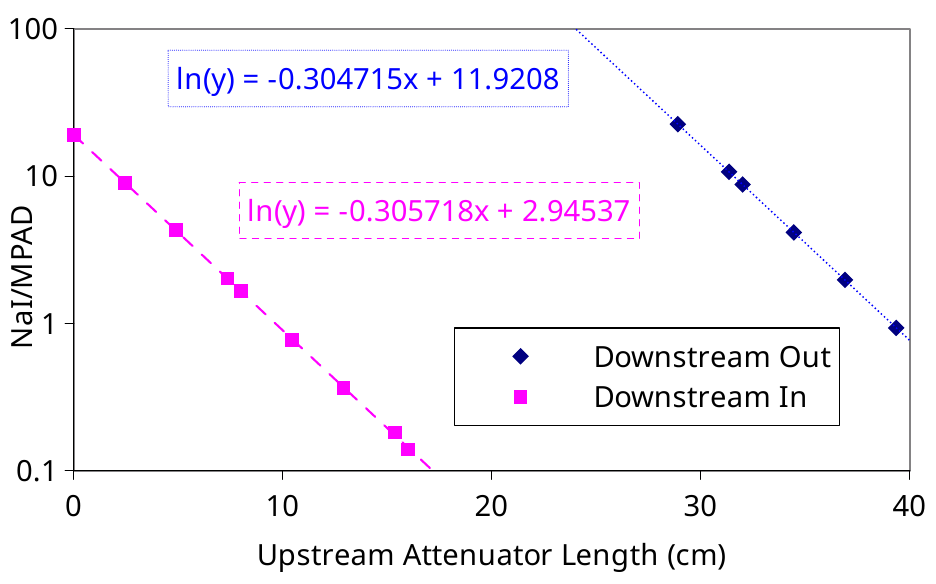}
    \caption{Example flux calibration data where each data point is a flux DAQ run. The blue diamonds were taken with the downstream attenuators removed, and the pink squares used a single thick downstream attenuator. The y-axis plots the flux incident on the Molly NaI detector after all corrections and background subtraction divided by the background subtracted counts from the MPAD detector. The y-intercept of a fit curve can be interpreted as the MPAD calibration if all upstream attenuators were hypothetically removed. }
    \label{fig:basicfits}
\end{figure}

The following measurements can be performed during experimental campaigns to calibrate the 1PAD, 4PAD, or other similar devices for absolute flux measurement. In each calibration, two sets of measurements are made with the Molly detector in the beam: one where the upstream attenuators are varied and those downstream are removed, and one where the upstream attenuators are varied with constant downstream attenuation added (see Fig.~\ref{fig:basicfits}). The result of these measurements and subsequent analysis are functions mapping from a measured 1PAD or 4PAD rate to the absolute $\gamma$-ray flux incident on the NaI detector at the end of the beamline. The data analysis inputs are the upstream attenuator lengths, and the rates measured in the various detectors. 

In the first set of measurements, the upstream attenuation is varied with all downstream attenuators removed from the beam. Starting with all upstream attenuators in to protect the Molly detector from high rates, they are incrementally removed. All available upstream combinations meeting the following conditions should be measured: the yields rates in the Molly detector and device being calibrated are significantly above room background, but the Molly rate is below $\sim25$ kHz. A flux DAQ run is taken at each combination, long enough for at least $2\times10^4$ counts per relevant device to be collected, or 45 s, whichever is longer. 

The second set of measurements is made by inserting a large amount of attenuation in the downstream position, such that the Molly detector count rate does not exceed 25 kHz with all upstream attenuation removed. The upstream attenuators are then varied over all unique combinations such that the counting rates in the paddle and NaI detector remain sufficiently above background. The counting time guidelines from the first set still apply. The attenuation coefficient (slope) fit parameter in both sets of measurements (see Fig.~\ref{fig:basicfits}) is sensitive to the upstream attenuator material.

As shown in Fig.~\ref{fig:basicfits}, the incident photon rate measured with the Molly detector is divided by the MPAD2 (or MPAD) rate after dead time corrections and background subtraction. This divides out momentary fluctuations in accelerator output without changing the parameter associated with the attenuation coefficients. The y-intercepts of the fit curves $b_{in}$ and $b_{out}$ correspond to the full removal of the upstream attenuators. This means that the fraction of the beam removed by the downstream attenuator can be calculated from fit parameters as $I_{in}/I_{out}=e^{b_{in}-b_{out}}$. This intensity ratio is used in the next step to calculate the true flux incident on the device(s) being tested for linearity near full flux with the downstream attenuator in.

\begin{figure}
    \centering
    \includegraphics[width=0.9\linewidth]{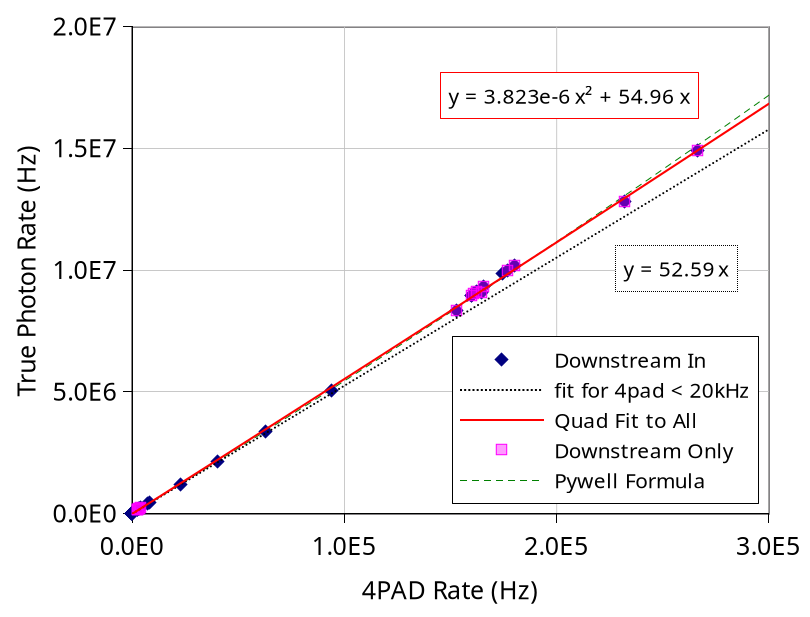}
    \includegraphics[width=0.9\linewidth]{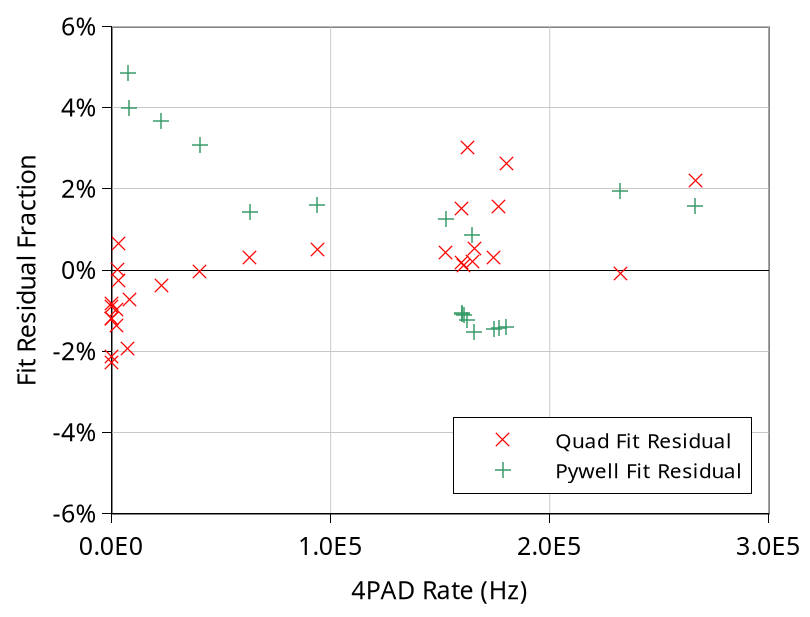}
    \caption{\underline{Above}: The measured 4PAD rate versus total incident flux at 100 MeV, showing the measured nonlinearity in the paddle response. Data points came from a mix of calibration sets. The y-axis shows the flux that would be incident on the Molly detector if there were no downstream attenuation. A quadratic function is used to estimate nonlinearity (red line). For reference, a linear fit is also performed in the region where the 4PAD is effectively linear. At $1.5\times10^7 \gamma/s$, nonlinearity was an $\sim8\%$ effect in this configuration. The Pywell curve shows Equation \ref{eq:pywell} for $\varepsilon_v=0.01425, \varepsilon_{3F}=0.01877$. "Downstream in" refers to measurements with a fixed downstream attenuator thickness and variable upstream thickness. "Downstream only" are measurements with the upstream copper removed. \underline{Below}: Residuals from fits in the above plot of the form (data-fit)/data. The rates in all detectors except the paddle under calibration were kept in the linear regime.}
    \label{fig:4pad_nonlin}
\end{figure}

The linearity of the paddle being calibrated is measured directly with a combination of calibration sets (see Fig.~\ref{fig:4pad_nonlin}). Many of the points will be in the linear regime (4PAD $\le 20$ kHz), while the sets taken without upstream attenuation expose the paddle to full beam. Variation in accelerator output from run to run helps with mapping out the shape of the function when no upstream attenuators are present. A quadratic function mapping measured paddle rate $r_{pad}$ (after dead time correction and background subtraction) into total $\gamma/s$ of the form $F(r_{pad})=g r_{pad}^2 + h r_{pad}$, where $g$ and $h$ are free fit parameters. Note that this is the total flux as measured at the end of the beam line, so additional geometric factors such as target size, attenuation by experimental targets, attenuation by air, etc., must be accounted for separately. 

If multiple beam photons produce charged particles in the 4PAD radiator in the same 179 ns beam cycle, the result is nonlinearity in the flux measurement. A Poisson distribution is used to model the probability distribution for detecting a given number of photons in the same beam cycle. For typical rates of $10^8 \gamma$/s, roughly 18 photons pass through the system in each beam pulse, and roughly 2\% of these are detected. Overall, the 4PAD system becomes less efficient at high rates due to pileup effects in the veto paddle, as can be seen in Fig.~\ref{fig:4pad_nonlin}. Statistical effects from pileup in the veto and 3-fold sections were considered for the original 5-paddle system \cite{Pywell2009}, where Pywell \textit{et al.}~derived the equation
\begin{equation}
    %N_m = B e^{-\varepsilon_\nu(1-\varepsilon_m)\frac{N_\gamma}{B}} (1-e^{-\varepsilon_m \frac{N_\gamma}{B}})
    N_m = B \exp\left[-\varepsilon_\nu(1-\varepsilon_m)\frac{N_\gamma}{B}\right] \left(1-\exp\left[-\varepsilon_m \frac{N_\gamma}{B}\right]\right)
    %I tried to make this equ. a little more readible. SF
    \label{eq:pywell}
\end{equation}
where $N_m$ is the number of counts from the system logic, $B$ is the number of beam pulses delivered over the same period, $\varepsilon_\nu$ is the veto efficiency, $\varepsilon_m$ is the flux detection efficiency, and $N_\gamma$ is the number of incident photons. This expression was originally checked against GEANT4 simulations of the original 5-paddle geometry \cite{Pywell2009}. The new system does not rely on these corrections, as the nonlinearity is measured directly. 

The use of Eq.~\eqref{eq:pywell} with the 4PAD in many past experiments motivated checking those methods against direct measurement. Data taken with 100 MeV photons shown in Fig.~\ref{fig:4pad_nonlin} includes a fit of Eq.~\eqref{eq:pywell} using the veto and 3-fold efficiencies as free parameters. The result was $\varepsilon_v=0.0143 \pm 0.0025, \varepsilon_{3F}=0.01877 \pm 0.00009$ with $\chi^2/{dof}=1.48$. These values were fed back into Eq.~\eqref{eq:pywell} and the total 4PAD efficiency at low rate (2.5 kHz) was found to be the same as $\varepsilon_{3F}$ in this limit (where the difference in fit residuals between the methods is largest). For comparison with the total efficiency calculation based on the fit, the same total efficiency was calculated directly from seven calibration runs with comparably low count rates taken on the same day, yielding $\varepsilon_{4P}=0.0183\pm0.0004$ assuming a $2\%$ attenuation due to air and target material in beam between the 4PAD and Molly detector. These independently determined efficiency estimates agree within uncertainties, and in general Eq.~\eqref{eq:pywell} was found to be a good model of the 4PAD system.

\begin{figure*}
    \centering
    \includegraphics[width=1.0\linewidth]{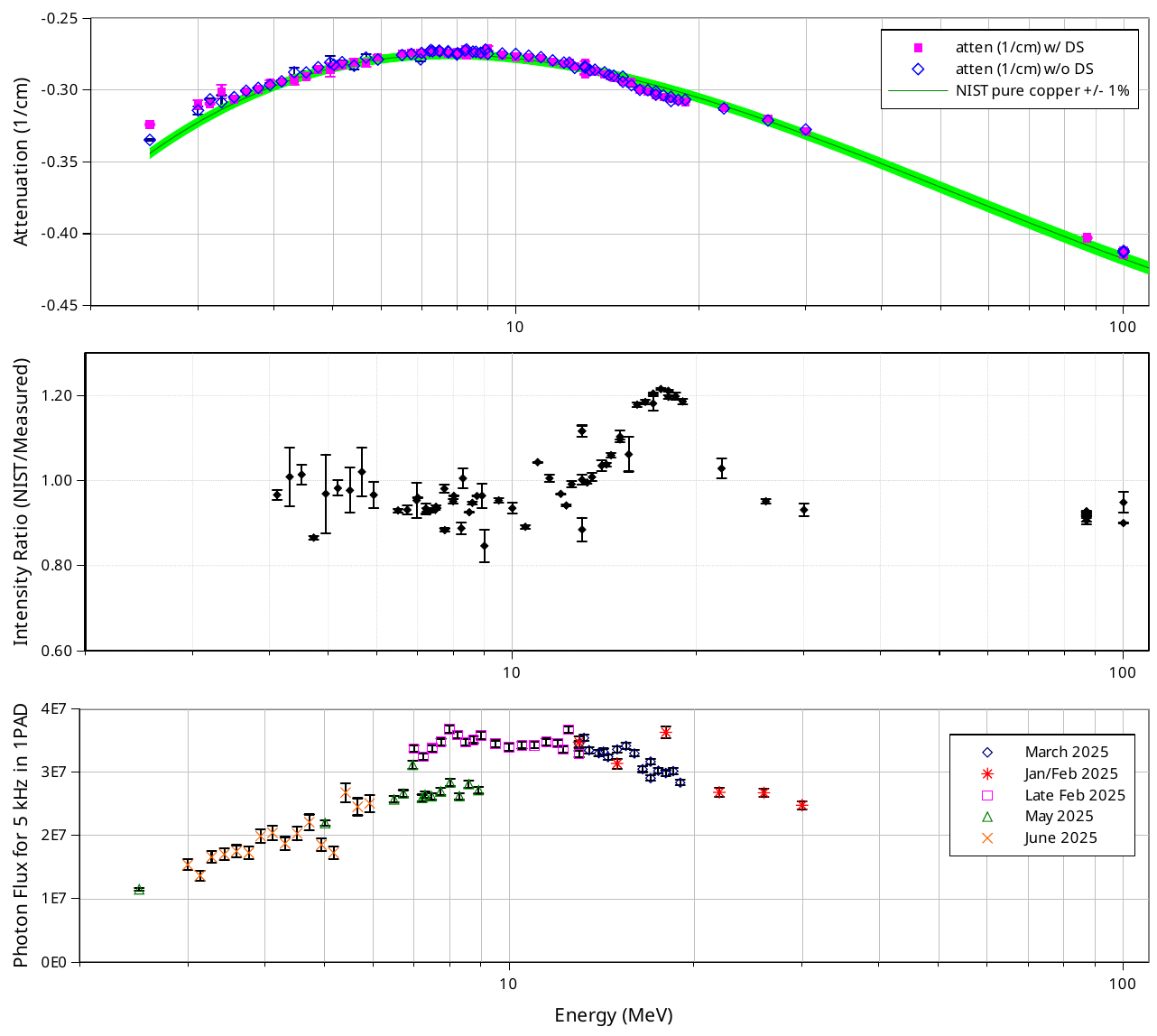}
    \caption{\underline{Above:} Measured attenuation coefficients for pure copper compared with those from NIST. A single thick intermediate attenuator was remotely moved in and out of the beam to measure a wide range of incident fluxes at each energy (though the thickness was altered depending on the beam energy and expected flux). Blue points show results of the calculation using only the upstream attenuators. The red squares include the downstream (DS) attenuators and show no net systematic shift. The green band represents a $\pm 1\%$ systematic on the NIST calculations. \underline{Middle:} The ratio of photons expected to pass through the downstream attenuator given the NIST coefficient, divided by the same for our measured coefficient. This demonstrates the importance of measuring attenuation coefficients in-situ. Photonuclear effects associated with the GDR (section \ref{sec:Photoabsorption}) can be clearly seen from 11-20 MeV. \underline{Below:} The calculated photon flux on the Molly detector given a 5 kHz rate from the single paddle detector categorized by campaign. The jump in efficiency between February and March was caused by changing the position of the single paddle by $\sim1$ mm, which also highlights the importance of in-situ calibrations during each campaign.}
    \label{fig:vsnist}
\end{figure*}

\begin{figure}
    \centering
    \includegraphics[width=1\linewidth]{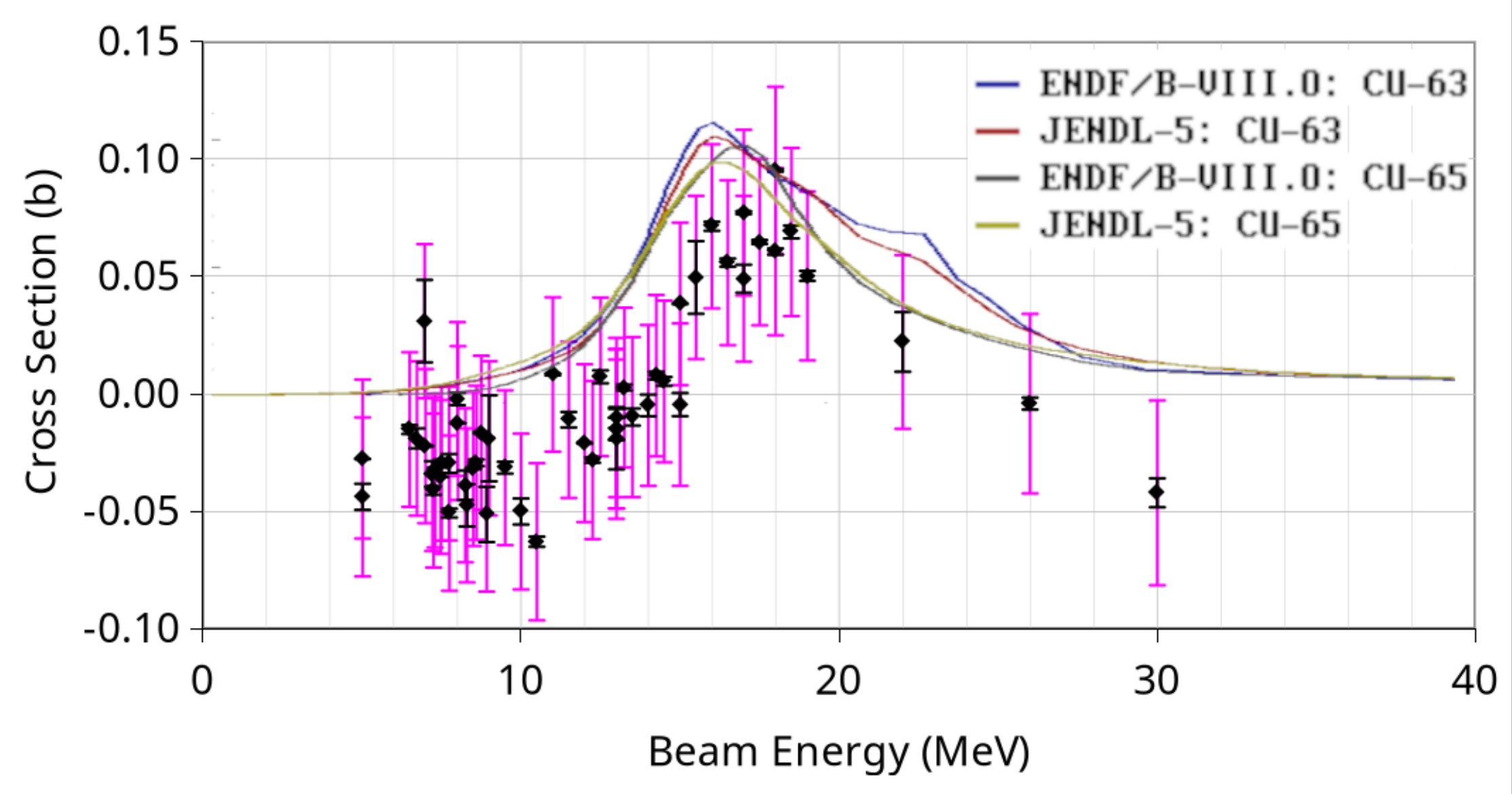}
    \caption{Extraction of total photonuclear cross section shape and magnitude from parasitic data taken near the GDR with natural Cu. NIST XCOM predictions and copper density from ASTM B187 are assumed, and no additional normalization or shifting has been performed. The black error bars represent uncertainty derived from a self-consistency check within each contributing data set. The pink error bars represent a 1\% systematic band from the theory calculations. Some of the spread in data points, particularly at low energies, is likely attributable to this data set coming from a mix of different collimator sizes, which can change the amount of overlap of the beam energy spectrum with individual strong states. A high-precision measurement of the copper density was not carried out as it is not required for flux calibrations, which also contributes to absolute systematic uncertainty without increasing the uncertainty on the shape.}
    \label{fig:meas_copper}
\end{figure}

%Attenuation coefficients for the given beam profile and attenuator materials are measured incidentally. The precision measurement of the attenuation coefficient also functions as a measurement of all atomic and photonuclear effects relevant to the material at a given energy. 
Fig. \ref{fig:vsnist} shows how the attenuation coefficient (proportional to the cross section including atomic and nuclear effects) is measured with sufficient precision to clearly observe $^{nat}$Cu$(\gamma,tot)$ reactions associated with the GDR. The $1\%$ error band on the NIST prediction is sufficient to bring the calculations into agreement with measurements. For the purpose of calibration, only self-consistency of the attenuator material in the beam is needed, and so the procedure is not optimized to reduce systematics on the absolute photo-absorption cross section. Estimated nuclear contributions to the measured attenuation coefficients are plotted on a linear scale in units of cross section in Fig.~\ref{fig:meas_copper} compared with evaluations for $^{65}$Cu and $^{63}$Cu \cite{ENDF, JENDL}. It would be reasonable to first order to attribute the apparent negative cross sections to normalization uncertainty associated with the XCOM calculations and knowledge of the copper density, but for illustrative purposes no offset or normalization change has been applied to the data.

%\clearpage

\section{Uncertainties} %%%%%%%%%%%%%%%
\label{sec:unc}

\begin{figure}
    \centering
    \includegraphics[width=1\linewidth]{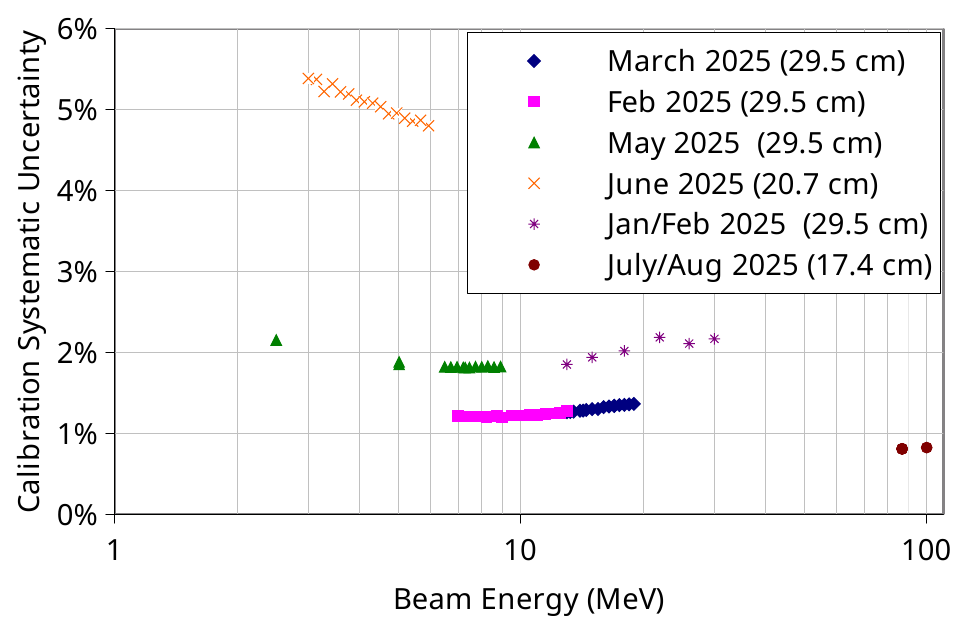}
    \caption{Systematic uncertainty associated with the calibration system derived from self-consistency of calculated downstream attenuator length for each campaign. The measured attenuation coefficient at each energy is used to calculate the transmitted intensity uncertainty at that energy given the overall uncertainty in calculated downstream attenuator lengths across each campaign. These estimates are calculated only from Molly and attenuator measurements, so they are not specific to the transmissive detector being calibrated.}
    \label{fig:systematics}
\end{figure}

The attenuation coefficients for the upstream and downstream copper can differ due to density variations between manufacturing batches, even for C10100 as defined by ASTM B187 ($\ge99.99\%$) used for the attenuators. To obtain a bound on overall systematic uncertainty (see Fig.~\ref{fig:systematics} and Eq.~\ref{eq:syst_est}), we assume that the attenuation coefficient measured for the upstream attenuators also applies to the downstream set, and then use the variation in calculated length of the downstream attenuator across all calibration sets and energies in a campaign to quantify any violation of the underlying assumptions about the system.
\begin{equation}
    %\sigma_i = (e^{-\mu_i(<L_{D}>_i+\sigma_{L_{Di}})} - e^{-\mu_i<L_{D}>_i})/e^{-\mu_i<L_{D}>_i}
    \sigma_i = (e^{\mu_i(<L_{D}>_i+\sigma_{L_{Di}})} - e^{\mu_i<L_{D}>_i})/e^{\mu_i<L_{D}>_i}
    \label{eq:syst_est}
\end{equation}
where $\mu_i$ is the (positive) measured attenuation coefficient at an energy indexed by $i$, $<L_{D}>_i$ is the mean of the downstream attenuator lengths calculated for each attenuator setting at the energy indexed by $i$, and $\sigma_{L_{Di}}$ is the standard deviation of the downstream attenuator lengths calculated for each attenuator setting at the energy indexed by $i$.

Overall systematic bounds are consistently near or below 2\% for all campaigns with the exception of the calibrations performed in June 2025, which used an abbreviated version of the procedure where fewer points were taken per calibration set. It should be emphasized that the larger uncertainty for this campaign was the result of intentional planning to optimize the use of accelerator time for the best overall measurement, and does not reflect inherent limitations of the calibration system. The variable downstream attenuators were only available for the July/August 2025 campaigns, which enabled the downstream length to be more precisely chosen to maximize the dynamic range of the system and hence the number of possible calibration points. A summary of the dominant uncertainties for each campaign is presented in Table \ref{tab:campaigns}.

Each calculation uses the downstream attenuation measured in-situ, so resulting calibration outputs are not reliant on measured photon absorption coefficients and precise knowledge of the attenuator material properties. At 100 MeV, direct tests of upstream versus downstream attenuation properties were also performed, which showed the different sets of copper to be consistent with each other. While the densities of the copper blocks are in fact stable, quantifying the uncertainty as in Eq.~\eqref{eq:syst_est} is inclusive of all factors which effectively produce such apparent variations, regardless of their origin or our awareness of them.

Systematic uncertainties related to the Molly detector efficiency are discussed in Section \ref{sec:nai} and listed in Table \ref{tab:molly_eff}. The key (energy-dependent) contributions come from geometric uncertainty about the details of the detector front face, and cross-section uncertainty for photonuclear reactions. 

The statistical uncertainty for all device count rates is below $0.7\%$ given the counting recommendations. Typically, at most one (the slowest counting) detector will be near this limit. The uncertainties for the slope and intercept parameters for a single overdetermined exponential fit (Fig. \ref{fig:basicfits}) are taken to be independent, which is a conservative estimate given some negative covariance between them. These are then propagated through the calculation. The same process is used when fitting the nonlinearity of the 1PAD and 4PAD detectors. The NaI dead time fit uncertainty is also propagated forward into point-by-point uncertainties used in the fits.

Each calibration set thus produces a quadratic function with uncertainties on both parameters used to map 1PAD (Fig. \ref{fig:1pad-nonlinearity}) or 4PAD (Fig. \ref{fig:4pad_nonlin}) count rate into photon flux, sometimes with non-negligible covariance between them. If physics measurements are made at beam energies without calibrations, these functions are then interpolated in energy, which contributes additional uncertainty whose details depend on the specific circumstances. The overall systematic uncertainty from calibrations is estimated from all sets as described above and in Eq. \ref{eq:syst_est}. This method is inherently conservative, as it includes contributions from systematics not explicitly enumerated, and considers lack of self-consistency caused by statistical fluctuations to be effectively a systematic effect. This calibration systematic applies to all flux measurement devices (including the mirror paddles).

The mirror paddles can have additional unique systematics due to its position before the beam collimator. The long-term stability of their efficiency depends on sufficiently consistent accelerator operation over the duration of a campaign. Intentional changes to the axis of the laser cavity (sometimes necessary to distribute mirror wear) in particular have a strong effect, as they require subsequent adjustments to the electron beam orbit, which changes central axis of the final $\gamma$-ray beam. However, over short timescales (i.e. hours), and with confirmation of stable accelerator parameters, the variability of MPAD is negligible. MPAD systematics (often sudden changes rather than gradual) need only be considered in detail if the MPAD is to be used directly as the main flux measurement device across a campaign rather than the 1PAD or 4PAD. 

\section{Comparisons with Activation Measurements} %%%%%%%%%%%%%%%
\label{sec:activation}

Flux measurements were cross-checked with activation measurements by measuring the cross section using the new flux measurement system and comparing with literature values. We cross checked the absolute flux at twelve photon energies using the $^{197}\mathrm{Au}(\gamma,n)$ reaction. This reaction has been extensively studied in the GDR region using continuous photon energy distributions from bremsstrahlung beams \cite{Fultz1962, Vogt2002, Goryachev1969, Nair2008}, monoenergetic photons from the in-flight annihilation of fast positrons \cite{Veyssiere1970}, and, more recently, monochromatic photons from laser Compton scattering \cite{Song2024, Hara2007, Gheorghe2025}. 
The very good agreement between the flux determined using our proposed technique and the activation measurements prompted us to provide new ${}^{197}\mathrm{Au}(\gamma,n)$ cross-section values for these incident beam energies, as described below. 

The advantages of using $^{197}\mathrm{Au}(\gamma,n)$ as a reference reaction are that Au is monoisotopic, $^{196}$Au has a convenient half-life (6.17 d), and produces a strong $\gamma$-ray line for post-irradiation measurements \cite{NDS196}. The decay of $^{196}\mathrm{Au}$ is well studied and the scheme of excited levels of $^{196}\mathrm{Pt}$ created after the $\beta^{+}$ decay of $^{196}\mathrm{Au}$ is not complicated. The main $\gamma$-ray energy and intensity used to determine the yield of the reaction products are listed in Table \ref{tab:196Aug_spectroscopic_data}.

\begin{table}[htbp]
\centering
\caption{Spectroscopic data from Ref.~\cite{NDS196} for the $^{196g}$Au nucleus produced after one neutron emission of $^{197}$Au.}
\begin{tabular}{c|cc}
\hline \hline
Nuclide  & \multicolumn{1}{c}{$^{196\text{g}}$Au}  \\
\hline
Decay mode & $\epsilon+\beta^+$, $93.0(3)$ \% &  \\ 
Half-life   & $6.1669(6)$ d  &  \\ 
$\gamma$ line (keV) &   355.73(5) & \\ 
$I_{\gamma}$ (\%)   &   87(3)   & \\ 
\hline \hline
\end{tabular}
\label{tab:196Aug_spectroscopic_data}
\end{table}

The gold samples were cut from a metal foil of natural composition and high chemical purity. The samples were 100 $\mu$m thick and had diameters of 1.27 and 1.905 cm. The foils were positioned in an irradiation container and aligned with respect to the $0^\circ$ FEL laser beam. The first foil was completely illuminated by the 1.52 cm collimated beam, while the second foil was only partially illuminated to provide consistency between the two activation measurements.

After irradiation for 2 hours, the gold foils were transferred to a low-background counting facility where the induced activity of $^{196}\mathrm{Au}$ was measured. A high-purity germanium (HPGe) detector with 60\% relative efficiency in combination with a Canberra model 2022 spectroscopy amplifier and a 16k multichannel analyzer were used. The detection system had a gain of 0.1 keV/channel and included a pileup-rejection system. The distance between the sample and the front face of the detector was 5 cm, and it was reproducible within $\pm 0.1$ mm. The detector system was surrounded by 10-cm-thick lead shielding. The energy and efficiency calibrations of the HPGe detector were carried out using standard $\gamma$-ray sources. The $\gamma$-activation measurement procedure used in this work is described in detail in Ref.~\cite{Gooden2024}.

Each foil was counted for several days to follow its decay. The counts in the full-energy peak associated with the $\gamma$-ray transition of interest were used to determine the activity of the sample. For this reason, the same counting geometry was used for each sample in order to maintain the same photon-detection efficiency.

The cross section $\sigma$ of the $^{197}\mathrm{Au}(\gamma,n)^{196g}\mathrm{Au}$ reaction, is given by the following activation equation:
\begin{equation}
\sigma = \frac{S \lambda C_k}{n \, \phi \, \epsilon_{\gamma} \,  
\left( 1 - e^{-\lambda t_i} \right) 
e^{-\lambda t_d} 
\left( 1 - e^{-\lambda t_m} \right)}  ,
\label{eq:flux}
\end{equation}
where $S$ is the number of detected $\gamma$ rays in the full-energy peak, 
$\lambda$ is the decay constant, $n$ is the number of target nuclei per unit area (1/cm), 
$\phi$ is the incident flux determined by the Molly detector ($\gamma$/s),
$\epsilon_{\gamma}$ is the detector efficiency, 
and $t_i$, $t_d$, and $t_m$ are the irradiation, decay, and measurement times, respectively. 
The quantity $C_k$ includes the combined effect of flux fluctuation, coincidence summing, self-absorption, isotopic abundance and purity, and finite sample size. Among these parameters, the self-absorption dominated the correction factors, and was found to be 1.038 for the 355.73 keV line. More specific information about these correction factors can be found in Ref.~\cite{Gooden2024}.

\begin{figure}
    \centering
    \includegraphics[width=1.0\linewidth]{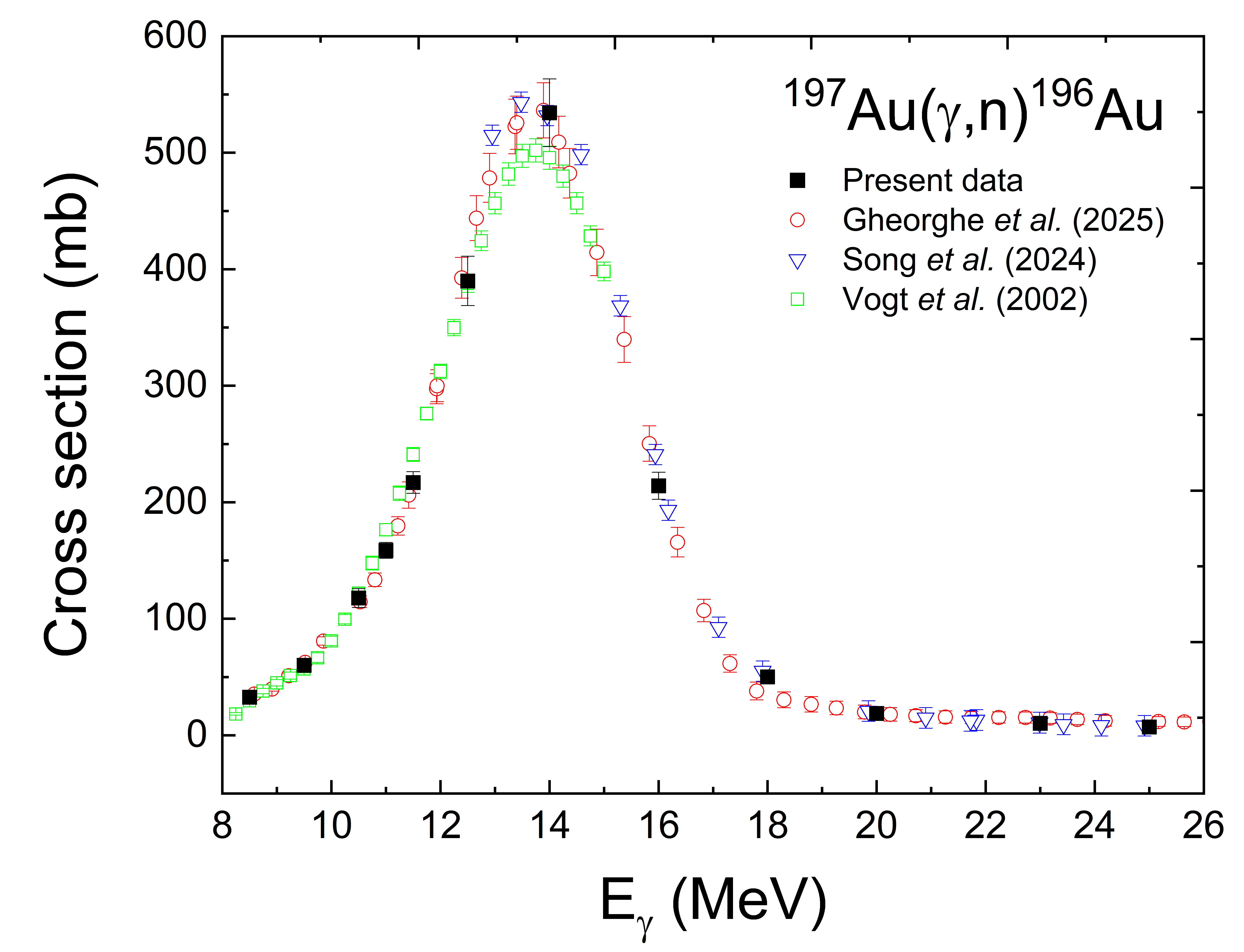}
    \caption{
     $^{197}$Au($\gamma,n$) photoneutron cross section data measured across the GDR region compared with data from Gheorghe \cite{Gheorghe2025}, Song \cite{Song2024}, and Vogt \cite{Vogt2002}}
    \label{fig:cs}
\end{figure}

The cross-section results for the $^{197}\mathrm{Au}(\gamma,n)$ reaction measured at twelve beam energies, ranging from 8.5 to 25.0 MeV, are shown in Fig.~\ref{fig:cs}
together with the cross section data from Refs.~\cite{Song2024, Vogt2002,Gheorghe2025}. These data are listed in Table \ref{tab:Au_cs}.
Of these three measurements, Ref.~\cite{Gheorghe2025} covers the entire GDR of the 
$^{197}\mathrm{Au}(\gamma,n)$ reaction, while in Ref.~\cite{Vogt2002} this reaction cross section was measured from 8.25 to 15 MeV, and in Ref.~\cite{Song2024} it was measured from 13 to 31 MeV. 

These measurements also confirm the validity of the cross sections reported in Refs.\cite{Song2024,Gheorghe2025} at the maximum of the GDR. The $^{197}\mathrm{Au}(\gamma,n)$
 cross section reported here also exhibits smaller uncertainties, owing to the significant improvement in the absolute photon-flux determination achieved using the new attenuation technique.

\begin{table}[htbp]
\centering
\caption{The $^{197}\mathrm{Au}(\gamma,n)$ reaction measured at twelve beam energies.}
\label{tab:Au_cs}
\begin{tabular}{cc}
\hline\hline
$E_{\gamma}$ (MeV) & Cross section (mb) \\ \hline
8.5                & 32.6 (1.4)         \\
9.5                & 60.1 (3.4)         \\
10.5               & 117.8 (8.0)        \\
11.0               & 158.6 (6.8)        \\
11.5               & 217.0 (9.3)        \\
12.5               & 390 (21)           \\
14.0               & 534 (29)           \\
16.0               & 214 (12)           \\
18.0               & 50.0 (2.7)         \\
20.0               & 18.7 (1.1)         \\
23.0               & 10.3 (0.6)         \\
25.0               & 7.1 (0.4)          \\ \hline\hline
\end{tabular}
\end{table}

\commented{
\begin{table*}[htbp]
\centering
\caption{Photon fluxes determined by activation technique compared with the calibration system. The uncertainty on the weighted average of literature values was taken to be the larger of either the spread between points or individual literature uncertainties.}
\label{tab:photon_fluxes}
\begin{tabular}{lcccccc}
\hline\hline
Source
& \multicolumn{6}{c}{Photon flux from the corresponding $\gamma$-ray beam energies [$\gamma$/s]} \\ 
\cline{2-7}
& $E_{\gamma} = 9.5$ MeV 
& $10.5$ MeV 
& $12.5$ MeV 
& $14.0$ MeV 
& $16.0$ MeV 
& $18.0$ MeV \\
\hline
~\cite{Gheorghe2025} 
& $1.16(7)\times 10^{8}$ 
& $1.20(6)\times 10^{8}$ 
& $1.51(8)\times 10^{8}$ 
& $3.93(2)\times 10^{8}$ 
& $2.75(2)\times 10^{8}$ 
& $2.65(6)\times 10^{8}$ \\

~\cite{Vogt2002} 
& $1.26(7)\times 10^{8}$ 
& $1.11(7)\times 10^{8}$ 
& {\color{red}$4.17(2)\times 10^{8}$ }
& $4.17(2)\times 10^{8}$ 
&  
&  \\

~\cite{Song2024} 
&  
&  
&  
& $3.91(2)\times 10^{8}$ 
& $2.68(1)\times 10^{8}$ 
& $2.06(5)\times 10^{8}$ \\

Weighted 
& $1.2(1)\times 10^{8}$ 
& $1.16(9)\times 10^{8}$ 
& $4.0(2.6)\times 10^{8}$ 
& $4.0(1)\times 10^{8}$ 
& $2.69(5)\times 10^{8}$ 
& $2.3(4)\times 10^{8}$ \\

& & & & & & \\[-0.1ex]
Measured
& $1.21(2)\times 10^{8}$ 
& $1.29(3)\times 10^{8}$ 
& $1.63(3)\times 10^{8}$ 
& $3.97(8)\times 10^{8}$ 
& $2.94(6)\times 10^{8}$ 
& $1.90(4)\times 10^{8}$ \\

Diff (\%) 
& $0 \pm 9$
& $11 \pm 8$
& $84 \pm 66$
& $1 \pm 4$
& $9 \pm 3$0
& $19 \pm 18$ \\
\hline\hline
\end{tabular}
\end{table*}
}

\section{Conclusions} %%%%%%%%%%%%%%%%%%%%%%%%%%%%%%%%%%%%%%%%%%%
\label{sec:conclusions}

We have commissioned and tested a system for measuring photon fluxes over the operational range of the High Intensity $\gamma$-Ray Source with an absolute uncertainty reliably below 3\%. These newly formalized capabilities will be useful to a broad range of current and future research programs. The key hardware elements are: mirror scattering detectors, multiple variable attenuator sets, in-beam paddle detectors, and the well-understood large NaI detector. Relevant second order effects (i.e. dead time, pileup, small angle scattering, neutron production) are accounted for. The final results are highly self-consistent, and also in agreement with literature values for activation of gold targets. Our $^{197}$Au$(\gamma,1n)$ cross-section data were reported. General recommendations for planning of flux calibrations are given in \ref{sec:planning}.

The calibration procedure also produces total photoabsorption cross section measurements for the attenuator material. We reported results for $^{nat}$Cu$(\gamma,tot)$ in which the shape and magnitude of the GDR are well-established and in general agreement with evaluations. 

\section{Outlook} %%%%%%%%%%%%
A promising future direction enabled by the new equipment is continuous beam measurement with the NaI detector and downstream attenuators in-beam after the target. This is not practical for many experiments due to background, but an activation experiment conducted in the UTR, for instance, could benefit. This also has the advantage of sampling the beam time structure continuously, as well as bremsstrahlung background contribution (after attenuation). Below 9 MeV (threshold for I($\gamma$,n)), activation of the NaI detector is not a concern, so the best possible flux monitoring uncertainty in this energy range would likely involve continuous monitoring with downstream attenuators in. Another possibility is the introduction of current-mode readout as an alternative to pulse counting for the 1PAD detector. This has the potential to drastically reduce the nonlinearity associated with high count rates. 

The attenuation technique used for the present HI$\gamma$S flux determination enables total photonuclear cross-section measurements to be extended to other nuclei, since interpreting the experimental results does not require assumptions about nuclear de-excitation. These measurements would allow for study the evolution of GDR parameters with mass number, as well as the configurational splitting of the GDR, for which experimental data for medium-mass nuclei remain scarce.

\section*{Acknowledgments}
The authors thank Mark Emamian and Brogan Thomas for engineering support. 
This work was supported by the following organizations and Grants:
The United States Department of Energy under Grant No. DE-FG02-97ER41033, %lab
the DOE/Office of Science Grant No. DE-SC0016581, %compton GW
the DOE/Office of Science Grant No. DE-SC0021199, %A Banu+students
the DOE/Office of Science Grant No. DE-SC0025227, 
the US Department of Homeland Security under Grant No. 20CWDARI00035-01-00, %CWMD photofission
the National Science Foundation under Grant No. 2232117, %Kent's grant to support S Estupian Jimenez
and the JMU Department of Physics and Astronomy. %A Banu+students
Portions of this work were performed under the auspices of the U.S. Department of Energy by Lawrence Livermore National Laboratory under Contract DE-AC52-07NA27344. The views expressed in this document are those of the authors and do not reflect the official policy or position of the U.S. Naval Academy, the Department of the Navy, the Department of War, or the U.S. Government.

\bibliographystyle{elsarticle-num} 
\bibliography{HIgS_flux_NIM}

\appendix
\section{Planning Recommendations}
\label{sec:planning}

The following recommendations assume a required total flux uncertainty of $\pm3\%$, which is now comfortably achievable without major impact on accelerator time. It appears to be generally possible to achieve $\pm2\%$, but that requires longer and more frequent calibrations and a more iterative planning approach near the beginning of the run. The 1PAD is generally recommended for beam energies below the GDR, though it can also be used at higher energies. The 4PAD system has typically been used at the highest energies, but can also be used as low as $\sim$ 6 MeV. If the flux is anticipated to be high enough that nonlinearity needs to be accounted for, the main experiment DAQ should preserve at least some coarse timing information related to the logic signals from the in-beam paddle detector. This way the flux can be estimated over a period of time significantly shorter than a production run for proper accounting of rate-induced nonlinearity.

The time needed to calibrate the 1PAD or 4PAD over its full dynamic range as described in Section \ref{sec:procedure} with the new system is $\le30$ minutes for beam energies 4-100 MeV for most commonly used collimator sizes and accelerator configurations. It is best to try to perform flux calibrations with beam representative of that used in the experiment. Therefore, calibrations should be interspersed with production runs rather than systematically at the beginning or end of the day, for instance. 

To minimize uncertainty on the luminosity, it is important that the target fit entirely within the area of the beam, or the beam fit entirely within the target. In the absence of experimental considerations that require the beam to be larger than the target (such as limited material), it is preferable for the target to be larger than the beam. This ensures that the Molly NaI detector samples the same $\gamma$-ray spectrum seen by the target. At high flux, it also minimizes rate-related effects, because the 1PAD and 4PAD devices only sample photons from those with a chance of interacting in the target. 

There are several checks of the flux measurement systems that should be performed during experiment setup. Often, it is possible to accomplish some of these measurements during FEL conditioning time before the experiment officially begins taking data, for example, the 4PAD gains and thresholds as detailed in Sec.~\ref{sec:4pad}. The 1PAD, MPAD, and MPAD2 detectors should not require threshold or gain adjustment under normal circumstances, but overnight background runs with the accelerator off should be collected with the flux DAQ. 

It is recommended practice to take concurrent runs with the flux DAQ and main experiment DAQ before the beam is suitable for experimental use (i.e.~during conditioning). This verifies that relevant logic signals count the same and provides an opportunity to cross calibrate the recorded spiking level. This should take less than an hour, but half a day should be available to resolve any problems.

If only a few beam energies will be used during the experiment, and/or the energies are spaced by more than $\sim1$ MeV apart, calibrating at each energy is recommended. In the case of experiments visiting dozens of energies for perhaps an hour each, interpolation of the calibrations across beam energies can be done with confidence if calibrations are taken close together in time and accelerator configuration. It is important to maintain good communication with the accelerator operators to remain aware of potentially consequential changes in accelerator configuration.

For experiments counting at the same beam energy for multiple weeks, taking 2-3 calibrations per week is generally recommended as a baseline. If the accelerator group anticipates challenges with operation, it may be prudent to have a higher density of calibrations early in the experiment. In general, the goal is to track gradual changes to the calibration should they occur and to make enough measurements to check the overall spread in calibration factors. 

For experiments conducted in the UTR without sensitivity to backgrounds associated with placing downstream copper attenuators in the beam after the target, the lowest flux uncertainty attainable may involve continuous measurement of the beam with the NaI detector. In this way, there are no uncertainty contributions from the 1PAD or 4PAD. The uncertainty on the attenuation of the downstream attenuator is the dominant factor. However, this method also prevents access to the GV, which can complicate the logistics of setting up and taking down other experiments.

\section{Reference Tables and Figures} %%%%%%%%%%%%%%%%%%%%%%%%%%%%%%%%%%%%%%%%%%%%%%%

Additional technical details on the execution of the flux systems, as described in Secs. 3-4, are provided for reference. 

\begin{table}[]
\centering
\caption{Table of beamline configurations used during each campaign, rough contributions from each major source of uncertainty (worst cases), and which figures each data set contributes to. The downstream attenuator lengths marked with an * used different copper pieces to form the downstream attenuator prior to commissioning the full set. The total uncertainty includes a $\pm0.7$\% factor for counting statistics.}
\label{tab:campaigns}
\begin{tabular}{|l|l|l|l|l|l|l|l|l|}
\hline
              & D.S. Atten & Mirror   & Paddle   & Calibration & Nonlin. & Molly $\epsilon_\gamma$ & Total       &                                                                                             \\
Campaign      & (cm)       & Detector & Detector & $\pm\%$     & $\pm\%$      & $\pm\%$                 & $\pm\%$ & Figures                                                                                     \\
\hline
Jan/Feb 2025  & 29.5*      & MPAD     & 1PAD     & 2.2\%       & 1.2\%        & 0.7\%                 & 2.7\%       & \ref{fig:vsnist}, \ref{fig:meas_copper}, \ref{fig:systematics}                              \\
Feb 2025      & 29.5*      & MPAD     & 1PAD     & 1.3\%       & 0.5\%        & 0.6\%                 & 1.7\%       & \ref{fig:vsnist}, \ref{fig:meas_copper}, \ref{fig:systematics}                              \\
March 2025    & 29.5*      & MPAD     & 1PAD     & 1.4\%       & 0.5\%        & 0.7\%                 & 1.8\%       & \ref{fig:basicfits}, \ref{fig:vsnist}, \ref{fig:meas_copper}, \ref{fig:systematics}         \\
May 2025      & 29.5*      & MPAD     & 1PAD     & 2.1\%       & 1.0\%        & 0.4\%                 & 2.5\%       & \ref{fig:1pad-nonlinearity}, \ref{fig:vsnist}, \ref{fig:meas_copper}, \ref{fig:systematics} \\
June 2025     & 20.7       & MPAD     & 4PAD     & 5.5\%       & 0.1\%        & 0.4\%                 & 5.6\%       & \ref{fig:4pad_spiking}, \ref{fig:vsnist}, \ref{fig:systematics}                             \\
July/Aug 2025 & 17.4       & MPAD2    & 4PAD     & 0.9\%       & 0.7\%        & 0.03\%                & 1.3\%       & \ref{fig:4pad_nonlin}, \ref{fig:vsnist}, \ref{fig:meas_copper}, \ref{fig:systematics}           \\
\hline
\end{tabular}
\end{table}

\subsection{4 Paddle System}
\label{sec:appn_4pad}

\begin{figure*}[]
    \centering
    \includegraphics[width=1\linewidth]{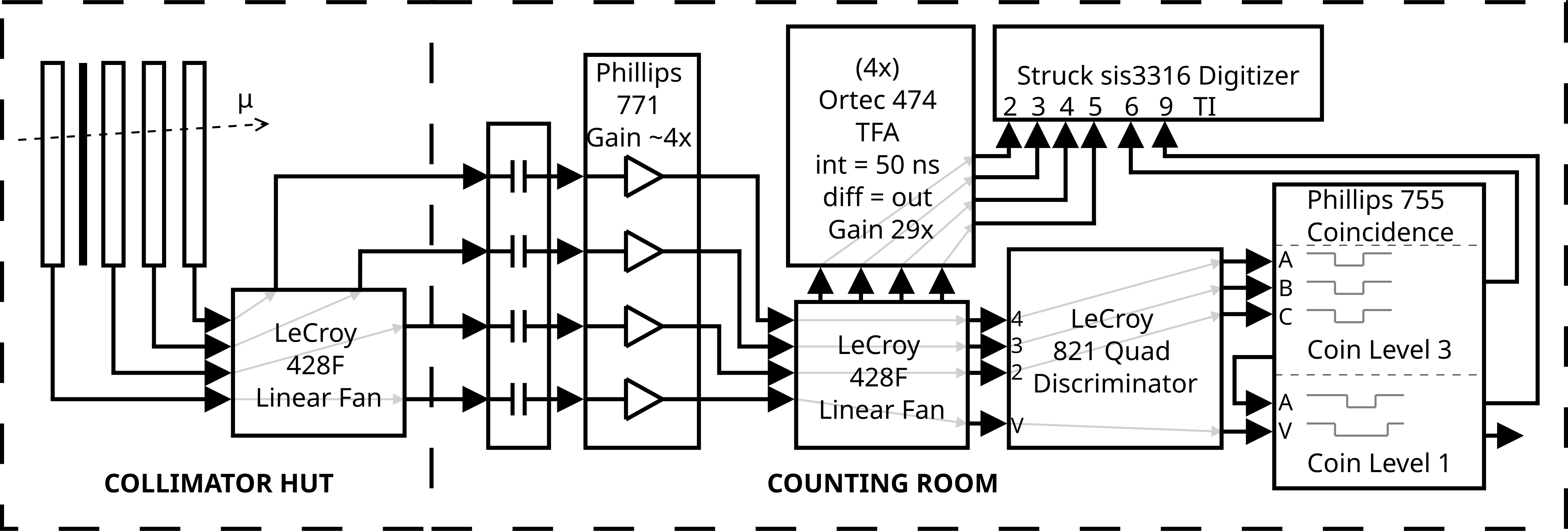}
    \caption{Electronics setup for the 4PAD system. A cosmic ray is depicted passing through and triggering all four paddles. The analog processing of all signals is identical. The final logic output is produced by the lower coincidence module which imposes the veto. The linear fan in the counting room duplicates the analog paddle signals and passes each to a timing filter amplifier with 50 ns integration time to condition the signal for the 125 MHz digitizer. These paddle pulse height monitor channels (2-5) are used when setting the discriminator thresholds.}
    \label{fig:4pad_elect}
\end{figure*}

The instrumentation used to produce the logic output of the 4PAD system, as discussed in Sec.~\ref{sec:4pad}, is documented in Fig.~\ref{fig:4pad_elect}. 

\subsection{NaI Detector}
\label{sec:appn_molly}
The efficiency of the Molly NaI detector was simulated using GEANT4 and numerical results are provided in Table \ref{tab:molly_eff}.

\begin{table}[]
\caption{Simulated Molly detector efficiency and systematic uncertainty assuming a lower integration bound of $E_\gamma/2$.}
\centering
\begin{tabular}{|lll|lll|}
\hline
$E_\gamma$ & $\epsilon_{NaI}$ & $\pm\epsilon_{NaI}$ & $E_\gamma$ & $\epsilon_{NaI}$ & $\pm\epsilon_{NaI}$ \\
(MeV) & & & (MeV) &  &  \\ \hline
0.5              & 0.965            & 0.010               & 19.5             & 0.983            & 0.004               \\
0.6              & 0.966            & 0.010               & 20               & 0.984            & 0.003               \\
0.8              & 0.965            & 0.009               & 20.5             & 0.985            & 0.003               \\
1                & 0.964            & 0.009               & 21               & 0.985            & 0.003               \\
1.25             & 0.963            & 0.008               & 22               & 0.987            & 0.002               \\
1.5              & 0.962            & 0.007               & 22.5             & 0.987            & 0.002               \\
2                & 0.962            & 0.006               & 23               & 0.988            & 0.002               \\
2.5              & 0.963            & 0.004               & 23.5             & 0.989            & 0.002               \\
3                & 0.964            & 0.004               & 24               & 0.989            & 0.002               \\
3.5              & 0.966            & 0.003               & 25               & 0.990            & 0.002               \\
4                & 0.967            & 0.002               & 26               & 0.991            & 0.001               \\
4.5              & 0.969            & 0.002               & 27               & 0.991            & 0.001               \\
5                & 0.970            & 0.002               & 28               & 0.992            & 0.001               \\
5.5              & 0.972            & 0.001               & 29               & 0.992            & 0.001               \\
6                & 0.974            & 0.001               & 30               & 0.993            & 0.001               \\
6.5              & 0.975            & 0.001               & 31               & 0.993            & 0.001               \\
7                & 0.977            & 0.001               & 32               & 0.993            & 0.001               \\
7.5              & 0.978            & 0.001               & 33               & 0.993            & 0.001               \\
8                & 0.979            & 0.001               & 34               & 0.994            & 0.001               \\
8.5              & 0.980            & 0.001               & 35               & 0.994            & 0.001               \\
9                & 0.981            & 0.001               & 36               & 0.994            & 0.001               \\
9.5              & 0.982            & 0.001               & 37               & 0.995            & 0.001               \\
10               & 0.982            & 0.001               & 38               & 0.995            & 0.001               \\
10.5             & 0.982            & 0.001               & 39               & 0.995            & 0.001               \\
11               & 0.982            & 0.002               & 40               & 0.995            & 0.001               \\
11.5             & 0.981            & 0.002               & 45               & 0.9956           & 0.0005              \\
12               & 0.980            & 0.003               & 50               & 0.9962           & 0.0003              \\
12.5             & 0.979            & 0.003               & 55               & 0.9965           & 0.0003              \\
13               & 0.978            & 0.004               & 60               & 0.9967           & 0.0003              \\
13.5             & 0.977            & 0.004               & 65               & 0.9970           & 0.0003              \\
14               & 0.976            & 0.005               & 70               & 0.9971           & 0.0003              \\
14.5             & 0.975            & 0.006               & 75               & 0.9973           & 0.0002              \\
15               & 0.974            & 0.006               & 80               & 0.9974           & 0.0003              \\
15.5             & 0.973            & 0.007               & 85               & 0.9975           & 0.0002              \\
16               & 0.973            & 0.007               & 90               & 0.9977           & 0.0002              \\
16.5             & 0.974            & 0.006               & 95               & 0.9976           & 0.0002              \\
17               & 0.975            & 0.006               & 100              & 0.9979           & 0.0002              \\
17.5             & 0.977            & 0.006               & 105              & 0.9978           & 0.0002              \\
18               & 0.979            & 0.005               & 110              & 0.9979           & 0.0002              \\
18.5             & 0.980            & 0.005               & 115              & 0.9980           & 0.0002              \\
19               & 0.982            & 0.004               & 120              & 0.9981           & 0.0001             \\ \hline
\end{tabular}
\label{tab:molly_eff}
\end{table}

\subsection{Attenuators}
\label{sec:appn_attn}

The measured lengths of the downstream attenuators are given in Table \ref{tab:dslengths}. 
Table \ref{tab:uscombo} lists all unique copper attenuator lengths provided by the upstream assembly. Likewise, Table \ref{tab:dscombo} lists all possible length combinations that are possible with the downstream attenuator set. Attenuation lengths that are duplicated by both sets, allowing for control and quantification of systematics between the two setups, are shown in bold.

\begin{table}[]
\caption{Lengths of the downstream copper attenuator blocks used in the measurements in this paper. Measurements were made at the block centers with an uncertainty of $\pm0.01$ mm.}
%The total of the measured lengths is 393.75 mm, which is 0.25 mm longer than the original design but within manufacturing tolerances
\centering
\begin{tabular}{|c|c|c|}
\hline
\textbf{Attenuator} & \textbf{Measured (mm)} & \textbf{Design (mm)} \\ 
\hline
A                & 49.05         & 49.00       \\
B                & 70.05         & 70.00       \\
C                & 80.04         & 80.00       \\
D                & 90.04         & 90.00       \\
E                & 104.57        & 104.50     \\ 
\hline
\end{tabular}
\label{tab:dslengths}
\end{table}

\begin{table}[]
 \caption{All possible lengths achievable with the upstream attenuator system are listed in the left column. Bold rows indicate that thickness is exactly reproducible with the new downstream attenuators. 1 indicates a segment is in beam, 0 means it is removed.}
 \centering
\begin{tabular}{|l|llllll|}
\hline
\textbf{Length} &  &  &    &    &   &    \\
\textbf{(cm)} & \textbf{2.45} & \textbf{4.9} & \textbf{8}   & \textbf{8}   & \textbf{8}   & \textbf{8}   \\
\hline
\textbf{0}           & \textbf{0}  & \textbf{0} & \textbf{0} & \textbf{0} & \textbf{0} & \textbf{0} \\
2.45                 & 1            & 0          & 0          & 0          & 0          & 0          \\
\textbf{4.9}         & \textbf{0}  & \textbf{1}  & \textbf{0} & \textbf{0} & \textbf{0} & \textbf{0} \\
7.35                 & 1            & 1           & 0          & 0          & 0          & 0          \\
\textbf{8}           & \textbf{0}  & \textbf{0} & \textbf{1}  & \textbf{0} & \textbf{0} & \textbf{0} \\
\textbf{10.45}       & \textbf{1}   & \textbf{0} & \textbf{1}  & \textbf{0} & \textbf{0} & \textbf{0} \\
\textbf{12.9}        & \textbf{0}  & \textbf{1}  & \textbf{1}  & \textbf{0} & \textbf{0} & \textbf{0} \\
\textbf{15.35}       & \textbf{1}   & \textbf{1}  & \textbf{1}  & \textbf{0} & \textbf{0} & \textbf{0} \\
\textbf{16}          & \textbf{0}  & \textbf{0} & \textbf{1}  & \textbf{0} & \textbf{1}  & \textbf{0} \\
\textbf{18.45}       & \textbf{1}   & \textbf{0} & \textbf{1}  & \textbf{0} & \textbf{1}  & \textbf{0} \\
\textbf{20.9}        & \textbf{0}  & \textbf{1}  & \textbf{1}  & \textbf{0} & \textbf{1}  & \textbf{0} \\
\textbf{23.35}       & \textbf{1}   & \textbf{1}  & \textbf{1}  & \textbf{0} & \textbf{1}  & \textbf{0} \\
\textbf{24}          & \textbf{0}  & \textbf{0} & \textbf{1}  & \textbf{1}  & \textbf{1}  & \textbf{0} \\
\textbf{26.45}       & \textbf{1}   & \textbf{0} & \textbf{1}  & \textbf{1}  & \textbf{1}  & \textbf{0} \\
\textbf{28.9}        & \textbf{0}  & \textbf{1}  & \textbf{1}  & \textbf{1}  & \textbf{1}  & \textbf{0} \\
\textbf{31.35}       & \textbf{1}   & \textbf{1}  & \textbf{1}  & \textbf{1}  & \textbf{1}  & \textbf{0} \\
32                   & 0           & 0          & 1           & 1           & 1           & 1           \\
\textbf{34.45}       & \textbf{1}   & \textbf{0} & \textbf{1}  & \textbf{1}  & \textbf{1}  & \textbf{1}  \\
36.9                 & 0           & 1           & 1           & 1           & 1           & 1           \\
\textbf{39.35}       & \textbf{1}   & \textbf{1}  & \textbf{1}  & \textbf{1}  & \textbf{1}  & \textbf{1} \\\hline
\end{tabular}
\label{tab:uscombo}
\end{table}

\begin{table}[]
\centering
 \caption{All possible lengths achievable with the new downstream attenuator system are listed in the left column. Bold rows indicate that thickness is exactly reproducible with upstream attenuators. 1 indicates a segment is in beam, 0 means it is removed.}
\begin{tabular}{|l|lllll|}
\hline
\textbf{Length}  & \textbf{A}   & \textbf{B}   & \textbf{C}   & \textbf{D}   & \textbf{E}     \\
\hline
\textbf{(cm)} & \textbf{4.9} & \textbf{7}   & \textbf{8}   & \textbf{9}   & \textbf{10.45} \\
\hline
\textbf{0}     & \textbf{0} & \textbf{0} & \textbf{0} & \textbf{0} & \textbf{0} \\
\textbf{4.9}   & \textbf{1}  & \textbf{0} & \textbf{0} & \textbf{0} & \textbf{0} \\
7              & 0          & 1           & 0          & 0          & 0          \\
\textbf{8}     & \textbf{0} & \textbf{0} & \textbf{1}  & \textbf{0} & \textbf{0} \\
9              & 0          & 0          & 0          & 1           & 0          \\
\textbf{10.45} & \textbf{0} & \textbf{0} & \textbf{0} & \textbf{0} & \textbf{1}  \\
11.9           & 1           & 1           & 0          & 0          & 0          \\
\textbf{12.9}  & \textbf{1}  & \textbf{0} & \textbf{1}  & \textbf{0} & \textbf{0} \\
13.9           & 1           & 0          & 0          & 1           & 0          \\
15             & 0          & 1           & 1           & 0          & 0          \\
\textbf{15.35} & \textbf{1}  & \textbf{0} & \textbf{0} & \textbf{0} & \textbf{1}  \\
\textbf{16}    & \textbf{0} & \textbf{1}  & \textbf{0} & \textbf{1}  & \textbf{0} \\
17             & 0          & 0          & 1           & 1           & 0          \\
17.45          & 0          & 1           & 0          & 0          & 1           \\
\textbf{18.45} & \textbf{0} & \textbf{0} & \textbf{1}  & \textbf{0} & \textbf{1}  \\
19.45          & 0          & 0          & 0          & 1           & 1           \\
19.9           & 1           & 1           & 1           & 0          & 0          \\
\textbf{20.9}  & \textbf{1}  & \textbf{1}  & \textbf{0} & \textbf{1}  & \textbf{0} \\
21.9           & 1           & 0          & 1           & 1           & 0          \\
22.35          & 1           & 1           & 0          & 0          & 1           \\
\textbf{23.35} & \textbf{1}  & \textbf{0} & \textbf{1}  & \textbf{0} & \textbf{1}  \\
\textbf{24}    & \textbf{0} & \textbf{1}  & \textbf{1}  & \textbf{1}  & \textbf{0} \\
24.35          & 1           & 0          & 0          & 1           & 1           \\
25.45          & 0          & 1           & 1           & 0          & 1           \\
\textbf{26.45} & \textbf{0} & \textbf{1}  & \textbf{0} & \textbf{1}  & \textbf{1}  \\
27.45          & 0          & 0          & 1           & 1           & 1           \\
\textbf{28.9}  & \textbf{1}  & \textbf{1}  & \textbf{1}  & \textbf{1}  & \textbf{0} \\
30.35          & 1           & 1           & 1           & 0          & 1           \\
\textbf{31.35} & \textbf{1}  & \textbf{1}  & \textbf{0} & \textbf{1}  & \textbf{1}  \\
32.35          & 1           & 0          & 1           & 1           & 1           \\
\textbf{34.45} & \textbf{0} & \textbf{1}  & \textbf{1}  & \textbf{1}  & \textbf{1}  \\
\textbf{39.35} & \textbf{1}  & \textbf{1}  & \textbf{1}  & \textbf{1}  & \textbf{1} \\\hline
\end{tabular}
\label{tab:dscombo}
\end{table}

\subsection{Data acquisition system}
\label{sec:appn_daq}

Table \ref{tab:channels} lists all input channels to the data acquisition system. 
Channels listed as self triggering use trapezoidal filters to generate the triggers. NIM signals were processed with peaking times of 24 ns (3 samples) and gap times of 32 ns (4 samples). The NaI detector trapezoidal filter used gap and peaking times of 400 ns (50 samples) for both triggering and energy measurements. %The Pb-glass detector used 80 ns (10 samples) for peaking and gap times. 

\begin{table}[]
\caption{Table of signals recorded by the flux DAQ. All analog front-ends are set to 50 $\Omega$ with dynamic range from -2 V to 0 V. The event-by-event signals create a unique record for each trigger including the timestamp, energy trapezoidal filter output, and integrations of different portions of the waveform. The 10 Hz signal can be internally fed back within the digitizer and used as an external trigger to record the spiking analog level, but the external trigger input (TI) cannot be used simultaneously. The 'HW Hist' acquisition mode refers to building the energy histogram in the digitizer without reporting event-by-event data. The 'event' acquisition mode means triggers on that channel are assigned timestamps and recorded individually.}
\centering
\begin{tabular}{|l|l|l|l|l|}
\hline
\textbf{Ch.} & \textbf{Type} & \textbf{Name} & \textbf{Trigger} & \textbf{Acq. Type} \\
\hline
0            & NIM           & 1PAD          & self             & HW Hist            \\
1            & NIM           & CPAD          & self             & HW Hist            \\
2            & analog        & VPAD (4PAD)   & TI               & HW Hist            \\
3            & analog        & PAD2 (4PAD)   & TI               & HW Hist            \\
4            & analog        & PAD3 (4PAD)   & TI               & HW Hist            \\
5            & analog        & PAD4 (4PAD)   & TI               & HW Hist            \\
6            & NIM           & 3-fold (4PAD) & self             & HW Hist            \\
7            & NIM           & MPAD          & self             & HW Hist            \\
8            & NIM           & PbGlass       & self             & HW Hist            \\
9            & NIM           & 4PAD          & self             & HW Hist            \\
10           & analog        & PbGlass       & self             & HW Hist            \\
11           &               & Spare         &                  &                    \\
12           & analog        & Molly NaI     & self             & Event\\
13           & NIM           & 10 Hz         & self             & Event\\
14           & analog        & Spiking Level & 10 Hz           & Event\\
15           & NIM           & MPAD2         & self             & HW Hist           \\ 
\hline
\end{tabular}
\label{tab:channels}
\end{table}

\subsection{Fast Beam Fluctuations}
\label{sec:appn_fluc}

\begin{figure*}
    \centering
    \includegraphics[width=1\linewidth]{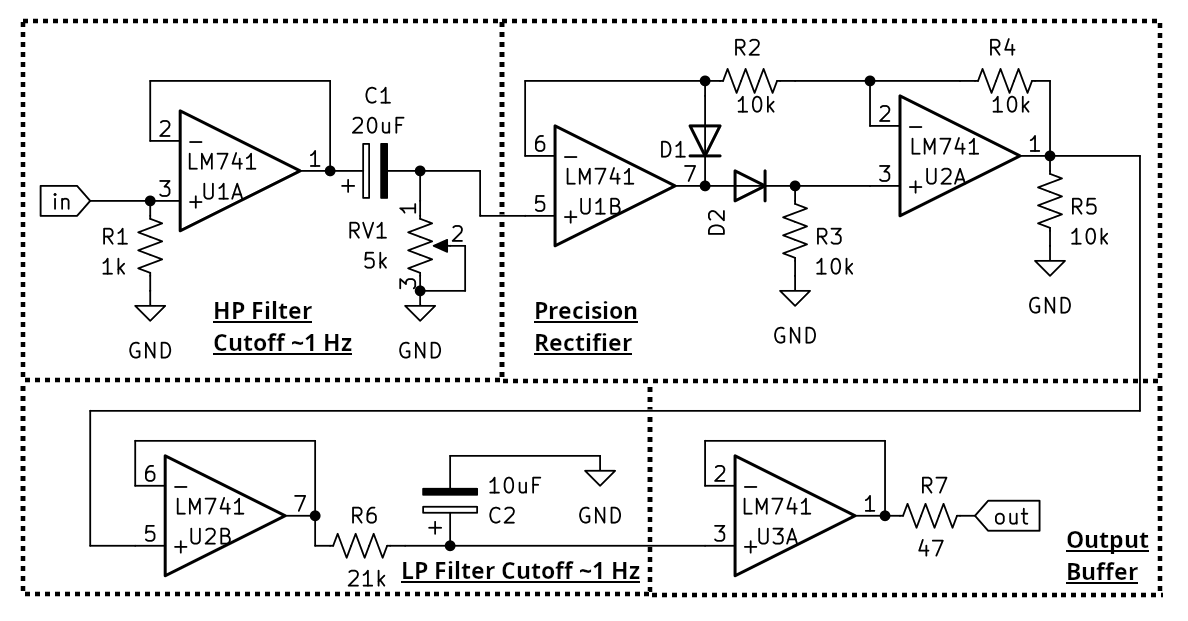}
    \caption{Schematic of the active rectifier and filter configuration comprising the precision rectifier box. The first stage rejects slow incoming baseline fluctuations to focus on components generally faster than 1 second. The second stage effectively behaves like an ideal rectifier without voltage drop. The third stage produces a moving average of the unipolar signal from the previous stage containing all the fast AC components to estimate the magnitude of deviation from baseline. The output buffer presents a standard impedance signal to subsequent electronics. Power electronics and supporting components are omitted.}
    \label{fig:rectifier}
\end{figure*}

The circuit diagram for the active rectifier circuit, used to monitor beam spiking, is shown in Fig.~\ref{fig:rectifier}.

\end{document}